\documentclass{SciPost}
\hypersetup{
    colorlinks,
    linkcolor={red!50!black},
    citecolor={blue!50!black},
    urlcolor={blue!80!black}
}

\usepackage{bvrshorthand}
\usepackage{booktabs}
\usepackage{fancyvrb}
\usepackage{physics}
\usepackage[bitstream-charter]{mathdesign}
\DeclareSymbolFont{usualmathcal}{OMS}{cmsy}{m}{n}
\DeclareSymbolFontAlphabet{\mathcal}{usualmathcal}

\usetikzlibrary{arrows.meta}

\definecolor{primaryBlue}{HTML}{1A3A5F}
\definecolor{accentGold}{HTML}{C5A059}
\definecolor{softGrey}{HTML}{F4F4F4}
\definecolor{codeBg}{HTML}{F7F7F2}

\begin{document}

\begin{center}{\Large \textbf{
An algorithm for polynomial linear programs
}}\end{center}

\begin{center}
Balt C. van Rees\textsuperscript{1} and Daren Wang\textsuperscript{2,3}
\end{center}

\begin{center}
{\bf 1} CPHT, CNRS, \'Ecole Polytechnique, Institut Polytechnique de Paris, Palaiseau, France
\\
{\bf 2} Universit\'e Paris-Saclay, 91190 Gif-sur-Yvette, France
\\
{\bf 3} Institut des Hautes \'Etudes Scientifiques, 91440 Bures-sur-Yvette, France
\end{center}

\begin{center}
December 10, 2026
\end{center}

\section*{Abstract}
{\bf
We present a primal algorithm for solving \emph{polynomial linear programs} (PLPs), the continuously infinite linear programs that arise in single-correlator studies of the numerical conformal bootstrap. Rather than recasting PLPs as semidefinite programs solved by interior-point methods, our algorithm alternates between a continuum search for candidate points and a finite-dimensional simplex step. The inclusion of candidate points computed with a Newton step yields near-quadratic convergence close to optimality. We have implemented the solver as the open-source \texttt{Julia} package \texttt{SPLP}. It builds on the \texttt{Arb} arbitrary-precision library and dynamically increases the working precision as needed. On single-correlator conformal bootstrap benchmarks, \texttt{SPLP} outperforms \texttt{SDPB} by up to two orders of magnitude, benefiting in particular from its relative insensitivity to the degree of the polynomials. We also analyze its asymptotic scaling and outline a generalization to polynomial matrix programs for multi-correlator bootstrap problems.
}

\vspace{10pt}
\noindent\rule{\textwidth}{1pt}
\tableofcontents\thispagestyle{fancy}
\noindent\rule{\textwidth}{1pt}
\vspace{10pt}

\section{Introduction}
This work considers \emph{polynomial linear programs}. These are specified by a finite collection $\cJ$ of $N$-dimensional vectors of polynomials, $p^J \in \R[x]^N$ for $J \in \cJ$, and one single vector $q \in \R^N$. The task is then to pick a set of triplets $(J_k, x_k, \lambda_k)$ with $k = 1,\ldots, K$ such that
\begin{equation}
    \label{linearconstraint}
    q + \sum_{k=1}^K \lambda_k \, p^{J_k}(x_k) = 0\,.
\end{equation}
For a generic choice of the $(J_k, x_k)$ this equation is a simple $N \times K$ linear system for the $\lambda_k$ and so it normally has a solution for any $K \geq N$. It becomes non-trivial because of the constraint that
\begin{equation}
    \forall k \qquad \lambda_k > 0\,,
\end{equation}
and because of our objective, which is to find
\begin{equation}
    \max\,\, \sum_k \xi^{J_k}(x_k) \lambda_k\,,
\end{equation}
for some given polynomials, $\xi^J \in \R[x]$ for every $J \in \cJ$. If $(J,x)$ could only take finitely many values, or equivalently all the polynomials would be of degree zero, then this would be a simple linear programming problem, for which there exist many algorithms and dedicated solvers. This paper presents an algorithm tailored to the continuously infinite generalization with polynomial functions.

\subsubsection*{Application to the (dual) numerical conformal bootstrap}
The main applications we have in mind are the `single-correlator' problems in the numerical conformal bootstrap \cite{rattazziBoundingScalarOperator2008}. This approach has revolutionized our understanding of conformal field theories in higher dimensions, as reviewed for example in \cite{Poland:2018epd}. It continues to be an active area of research, see for example \cite{Chang:2024whx} for a recent impressive study focusing on the three-dimensional Ising model. Although most of these large-scale studies are nowadays of the `multi-correlator' type, the smaller single-correlator studies remain a useful tool to learn about, for example, QFT in AdS \cite{Paulos:2016fap}, modular invariant partition functions \cite{hellermanUniversalInequalityCFT2011}, and other things.

We will not explain in detail how PLPs arise in the numerical conformal bootstrap, since this is explained well in various lecture notes \cite{simmons-duffinTASILecturesConformal2016,chesterWeizmannLecturesNumerical2021}. One caveat is that the literature starts from the dual (in the linear programming sense) formulation of the program, whereas what we stated above is the primal formulation. The difference is however inconsequential because, as we explain in appendix \ref{app:duality}, once we reach optimality on the primal side we have (implicitly) also constructed the optimal dual solution.

\subsubsection*{Comparison to other approaches}
In the numerical conformal bootstrap the vectors $p^{J}(x)$, which are vectors of derivatives of conformal blocks of spin $J$ and dimension $\Delta \sim x$, are not actually polynomials. This is why the authors of \cite{rattazziBoundingScalarOperator2008}, and many subsequent papers, simply ended up \emph{discretizing} the continuous variable $x$ into finitely many points. As we mentioned, the discretized problem is an ordinary linear programming problem and can then be numerically solved with a variant of a simplex solver.

The discretization approach works well enough for small linear programs. It however comes with the inherent problem that not all possible values of the $x$'s are admitted. One can of course try to improve this by dynamically refining the grid of $x$'s in the vicinity of the values that appear promising. One procedure for refinement was described already in \cite{el-showkSolving3dIsing2014} and a corresponding software package \texttt{JuliBoots} \cite{Paulos:2014vya} is freely available. More recently another refinement approach was discussed in \cite{Ghosh:2023onl}, again in a context where the $p^J(x)$ are not polynomials.

In \cite{Poland:2011ey} it was realized that there are in fact excellent approximations where the functions $p^J(x)$ become \emph{rational}, and after factoring out a positive denominator they become polynomials, resulting in a \emph{bona fide} PLP. It was however also realized that PLPs can be re-cast as \emph{semidefinite} programs.\footnote{To give an intuitive idea as to how positive semidefinite matrices arise, note that in the dual formulation one has to search for non-negative polynomials. An everywhere non-negative polynomial $d(x)$ is necessarily a sum of (at most two) squares, and can thus be re-written as $d(x) = m(x)^T D m(x)$ with $m = (1, x, x^2, \ldots)^T$ and $D \succeq 0$.} This led to the end of the cumbersome discretization methods and marked the introduction of standard semidefinite programming algorithms and software in the numerical conformal bootstrap.

Although initial studies were done with the freely available solver \texttt{SDPA} \cite{yamashita2010high,nakata2010numerical}, it was quickly realized that it is not very efficient for the class of semidefinite programs that appear in the single- and multi-correlator studies of the numerical conformal bootstrap. This led to the development of \texttt{SDPB} by Simmons-Duffin \cite{Simmons-Duffin:2015qma} in 2015, a semidefinite programming solver optimized for solving so-called \emph{polynomial matrix programs} or PMPs \cite{Simmons-Duffin:2015qma}, \emph{i.e.}, for the subclass of semidefinite programs appearing in the numerical conformal bootstrap. 

\texttt{SDPB} has become the \emph{de facto} standard software for numerical conformal bootstrap methods. In fact, it has also been used in various other `bootstrap' approaches where semidefinite programs arise, including scattering amplitudes and effective field theory positivity bounds \cite{Paulos:2017fhb,Homrich:2019cbt,Caron-Huot:2021rmr}, spectral geometry \cite{Bonifacio:2020xoc,Kravchuk:2021akc}, and quantum mechanics and spin systems \cite{Nancarrow:2022wdr}.\footnote{Not all of these applications give rise to PLPs or even PMPs, and significant speedups can likely be obtained by tuning \texttt{SDPB} to these specific use cases. For the S-matrix bootstrap, work in this direction will be presented in \cite{Guerrieri:2026toappear}.} Over the years the software has undergone major improvements \cite{Landry:2019qug,Chang:2024whx,Chang:2025interpolation}, and is now highly parallelizable and runs orders of magnitude faster than its first version. 

At its core \texttt{SDPB} uses the same primal-dual interior point algorithm as \texttt{SDPA}. The details of this well-known algorithm can be found in many textbooks, for example \cite{nocedal2006numerical}, and it is also clearly explained in \cite{Simmons-Duffin:2015qma}. For our purposes it is worth mentioning that it solves \emph{both} the primal and the dual problem at the same time.

The many successes of the current numerical bootstrap algorithms and the associated software cannot be overstated. On the other hand, we see no clear reason why (i) the translation of PLPs or PMPs into semidefinite programs, (ii) solving these with primal-dual interior point methods, and (iii) the specific choices made in the \texttt{SDPA}/\texttt{SDPB} implementations are optimal. We therefore believe it is important to continue to explore other algorithms and methods, for one in order to get an idea of what is possible in the world of algorithms and what general lessons can be learned.\footnote{Some other noteworthy suggestions for improvements of the numerical conformal bootstrap are in \cite{Reehorst:2021ykw,Liu:2023elz}, see also \cite{Reehorst:2026xnt}. These however are concerned with \emph{families} of PLPs or PMPs, which is certainly an interesting direction to explore since in physical applications the programs invariably come in continuous families. Here we are concerned with solving a \emph{single} PLP efficiently.}

\subsubsection*{Overview of the algorithm}
\begin{figure}[htbp]
    \centering
  \begin{tikzpicture}[
    font=\small\sffamily,
    stage/.style={
        draw=primaryBlue,
        thick,
        rounded corners=2pt,
        minimum height=1.15cm,
        align=center
    },
    data/.style={
        stage,
        minimum width=5.6cm,
        fill=softGrey
    },
    process/.style={
        stage,
        minimum width=5.6cm,
        fill=accentGold!16
    },
    simplex/.style={
        stage,
        minimum width=12cm,
        fill=accentGold!16
    },
    flow/.style={->, thick, primaryBlue, >={Stealth[scale=1.5]}},
    sideflow/.style={->, thick, primaryBlue!75, >={Stealth[scale=1.5]}},
    label/.style={
        fill=white,
        inner sep=2pt,
        text=primaryBlue!80!black,
        font=\scriptsize\sffamily
    }
]
    \node[data, minimum width=12cm] (basis) at (0,0)
        {\textbf{$N$ basis points}};

    \node[process] (search) at (-2,-2.05)
        {\textbf{Candidate point search}\\[-1pt]
         find local maxima, compute Newton step};

    \node[data] (candidates) at (-2,-4.10)
        {\textbf{$M$ candidate points}};

    \node[simplex] (simplex) at (0,-6.35)
        {\textbf{Simplex optimizer}\\[-1pt]
         select optimal basis from $N+M$ points};

    \draw[flow] ([xshift=-2cm]basis.south) -- (search.north);
    \draw[flow] (search.south) -- (candidates.north);
    \draw[flow] (candidates.south) -- ([xshift=-2cm]simplex.north);

    \draw[sideflow] ([xshift=2cm]basis.south) -- ([xshift=2cm]simplex.north);

    \draw[flow]
        (simplex.west) -- (-6.75,-6.35)
        -- node[label, rotate=90] {updated basis} (-6.75,0)
        -- (basis.west);
\end{tikzpicture}
    \caption{The two-step algorithm. Given $N$ `basis' points, we run a search to find $M$ new `candidate' points. We then run a standard simplex algorithm to find, out of all these points, $N$ `updated basis' points which improve the objective. The cycle is then repeated with the updated basis points until convergence is reached. In an optimistic scenario the updated basis points will consist entirely of candidate points, but in actuality they are almost always a mixture of candidate points and old basis points. Note also that the number $M$ is an outcome of the search process and may change at every iteration. Typically, $M$ ranges from $3N/2$ to $3N$, see section \ref{sec:complexity}. \label{fig:two_steps}}
\end{figure}
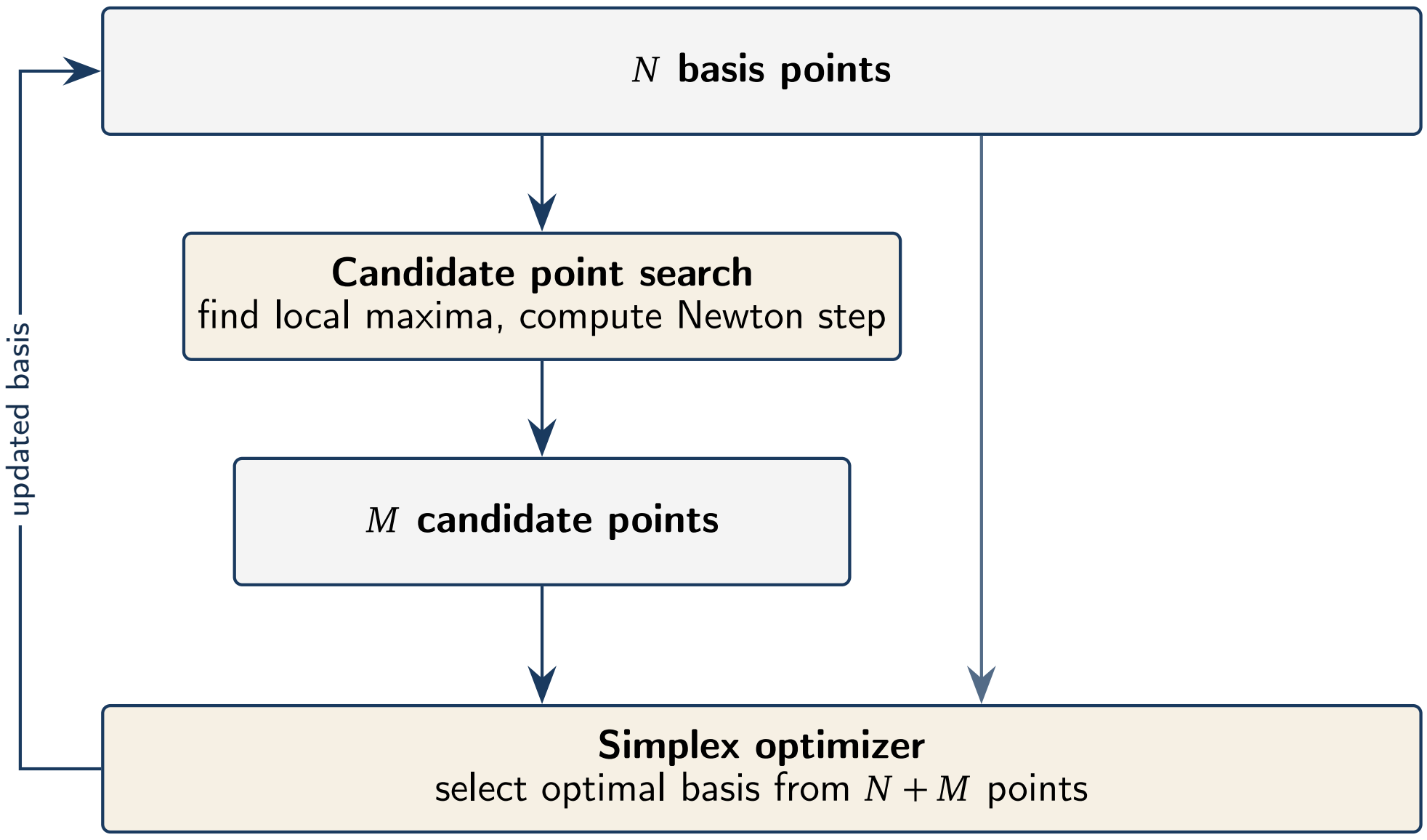

The algorithm we propose is similar to the usual simplex algorithm. In particular, at every stage we will have $N$ so-called \emph{basis} points $(J_k, x_k)$ with $k = 1, \ldots, N$, whose $\lambda_k$ are determined by solving the linear system corresponding to equation \eqref{linearconstraint}. Given those, we find a finite set of promising \emph{candidate} points $(J_m, x_m)$ with $m = 1, \ldots, M$ for some dynamically determined $M$, using a method we will explain shortly. We then run a standard simplex algorithm (reviewed below) to check which of the basis points can be swapped out in favor of candidate points. The simplex algorithm terminates in finitely many steps, and we are left with those $N$ new basis points that correspond to the best possible subset of the $N+M$ points we started with. We then return to the continuum problem, and use the new basis points to find another set of candidate points $(J_m, x_m)$ with  $m = 1, \ldots, M'$. We then restart the simplex algorithm with the new candidate points, and repeat the whole cycle until convergence. We depict the complete algorithm schematically in figure \ref{fig:two_steps}.

The alternating structure between (i) searching for candidate points in the continuum theory, and (ii) solving the linear program with a discrete set of candidate points is the first main novelty of our algorithm. The second is that we use a \emph{Newton method} in our search for candidate points. This turns the continuous nature of the PLP, usually seen as a massive hindrance, to our advantage, since it allows one to take derivatives of the objective with respect to the position of the points! As in any Newton method we expand to second order and then solve for the stationary point to determine how the candidate points are approximately supposed to be shifted. As we will see, the inclusion of the `Newton candidate points' so determined leads to a spectacular near-quadratic convergence close to optimality.

\subsubsection*{SPLP}
An implementation of our algorithm can be found in the Solver for Polynomial Linear Programs \texttt{SPLP}, written in \texttt{Julia} \cite{Bezanson2017julia}. It is freely available at
\begin{center}
\texttt{\url{https://gitlab.com/vanrees/polynomial\_linear\_programming}}
\end{center}
and released under the MIT license. The details of the program will be discussed below.

\section{Algorithm}
In this section we will, after some preliminary work, discuss the proposed algorithm in detail.

\subsection{Exact setup}
\label{subsec:setup}
Let us first precisely state the problem we formulated in the introduction.

Consider a finite set $\cJ$, and for each $J \in \cJ$ an $N$-dimensional vector of polynomials $p^J \in \R[x]^N$ and another polynomial $\xi^J \in \R[x]$. We also have a constant vector $q \in \R^N$. Then, let us consider the problem of finding a set of $N$ triples $(\lambda_n, x_n, J_n)$ with $n \in \{ 1, \ldots, N\}$ to find
\begin{align}
    \label{theLP}
    &\text{max} \, \sum_n \xi^{J_n}(x_n) \lambda_n  \\
    &\text{such that}\quad 
    \begin{aligned}[t]
    &q + \sum_{n=1}^N \lambda_n p^{J_n}(x_n) = 0 \in \R^N\\
    &\forall n: \lambda_n > 0\\
    &\forall n: 0 \leq x_n \leq 1\,.
    \end{aligned} \nn
\end{align}
We call this a \emph{polynomial linear program}.

\subsubsection*{Range of the $x$ values}
In the introduction we did not mention the constraint that the $x_k$ live in the unit interval, \emph{i.e.},
\begin{equation}
    \forall k \qquad 0 \leq x_k \leq 1\,.
\end{equation}
Such a constraint in fact suffices for \emph{all} programs where $x$ is constrained to lie in any other finite or semi-infinite interval, as is always the case in conformal bootstrap applications. To see this, note first that an affine transformation $x \mapsto a x + b$ preserves the polynomial nature of the $p^J$ and can be used to map the unit interval to any desired finite interval. Second, any semi-infinite interval can be trivially shifted, and reflected if necessary, to $[0,\infty)$. But a problem with a vector of polynomials $p$ whose argument is restricted to $[0,\infty)$ is equivalent to a problem with a vector of polynomials $\tilde p$ defined as
\begin{equation}
    \tilde p(x) \colonequals (1-x)^d \, p\p{\frac{x}{1 - x}} \,, \qquad \tilde \xi(x) \colonequals (1-x)^d \, \xi\p{\frac{x}{1 - x}}\,,
\end{equation}
and whose argument is restricted to $[0,1)$. Here $d$ is the highest degree among the $N$ components of $p$ and $\xi$. The extra denominator $(1-x)^d$ can be absorbed in the $\lambda_k$ since it is non-negative in the unit interval.

Note that one of the $x_k$ could equal 1 in the new problem. This corresponds to a limiting scenario in the old problem, where one of the $x_k \to \infty$ with $\lambda_k$ scaling appropriately. (In the conformal bootstrap this would correspond to an operator with an infinite scaling dimension.) In our examples such operators were not present at optimality, but they did occur at intermediate stages.

If desired, the algorithm and source code of \texttt{SPLP} can easily be adapted to include the case where the $x_k$ are completely unrestricted.

\subsection{The pivot operation}
\label{subsec:pivot}
The goal of this subsection is to explain the \emph{pivot} operation, which explains how to swap in a candidate point in favor of a less optimal basis point. The concepts and notation we introduce here will be used throughout the paper.

Suppose we are given a configuration $(x_k, J_k)$ with $k \in \{1, \ldots, K\}$. Let $P \in \R^{N\times K}$ be the matrix whose columns are the $p^{J_k}(x_k)$, so
\begin{equation}
    P = \begin{pmatrix} p^{J_1}(x_1) & \ldots & p^{J_K}(x_K)\end{pmatrix} \,.
\end{equation} 
Since we work with $K = N$, $P$ is actually square, and we will assume it to be invertible. We can then write our fundamental constraint, equation \eqref{linearconstraint}, as
\begin{equation}
    \lambda = - P^{-1} q\,.
\end{equation}
Now consider adding a $(K+1)$'th point $(\hat J, \hat x, \hat \lambda)$ with, of course, $\hat \lambda > 0$. The other $\lambda_k$ will have to change with some quantity $\delta \lambda_k$ to accommodate this point, in the sense that
\begin{equation}
    q + P (\lambda + \delta \lambda) + p^{\hat J}(\hat x) \hat \lambda = 0 \,,
\end{equation}
and therefore
\begin{equation}
    \delta \lambda = - P^{-1} p^{\hat J}(\hat x) \hat \lambda\,.
\end{equation}
The net change in the objective is thus
\begin{equation}
    \sum_k \xi^{J_k}(x_k) \delta \lambda_k + \xi^{\hat J}(\hat x) \hat \lambda = \hat \lambda \p{- \xi^T P^{-1} p^{\hat J}(\hat x)  + \xi^{\hat J}(\hat x) } \,,
\end{equation}
where $\xi$ is shorthand for the $K$-dimensional vector with components $\xi^{J_k}(x_k)$. For later reference we write the right-hand side as
\begin{equation}
    \label{lambdasigma}
    \hat \lambda\, \sigma^{\hat J}(\hat x)\,,
\end{equation}
where we defined the polynomials:
\begin{equation}
    \label{sigmadefinition}
    \sigma^J(x) \colonequals - \xi^T P^{-1} p^{J}(x)  + \xi^{J}(x)\,.
\end{equation}
Since $\hat \lambda > 0$, our new point $(\hat J, \hat x)$ only improves the state of affairs if
\begin{equation}
    \label{xhatcondition}
    \sigma^{\hat J}(\hat x) > 0\,.
\end{equation}
If this condition is obeyed the most progress is obviously made by making $\hat \lambda$ as big as possible, which means increasing it until one of the other $\lambda_k$ becomes zero. We then `pivot': we remove the point with zero coefficient from the basis, and add the new point $(\hat J, \hat x)$.

The pivot operation is the foundation of the simplex algorithm to linear programming. In an ordinary linear program one has finitely many candidate points $(\hat J, \hat x)$, and pivots are carried out until there are no points left obeying equation \eqref{xhatcondition}. By the convexity of the underlying problem, we can then be sure that an optimal point is reached and the algorithm terminates.

In our case the set of $(\hat J, \hat x)$ varies continuously. Before we discuss an efficient method for selecting suitable candidate points from this infinite set, we first have to discuss the nature of the optimal solution.

\subsection{The optimal solution and late-stage difficulties}
\label{subsec:optimal}
In this subsection we will discuss the specific features of the optimal solution for continuous linear programs. It differs significantly from the optimal solution of ordinary (discrete) linear programs, and we will explain that this brings about specific difficulties that our algorithm (and its implementation in \texttt{SPLP}) are designed to circumvent.

Suppose we have reached an optimal point of our problem \eqref{theLP}. Then no pivot should be able to improve the objective, so necessarily
\begin{equation}
    \label{optimalitycondn}
    \text{optimality}\qquad \Rightarrow \qquad  \sigma^{J}(x) \leq 0\, \qquad \forall J \in \cJ \, \wedge\,  \forall x \in [0,1].
\end{equation}
Notice, however, that all the points $(J_k, x_k)$ in the basis obey:
\begin{equation}
    \label{basiscondn}
    \sigma^{J_k}(x_k) = 0\,,
\end{equation}
simply because $p^{J_k}(x_k)$ is just one of the columns in $P$ so the two terms in equation \eqref{sigmadefinition} cancel each other. This is also a natural condition, since adding a point that is already in the basis should obviously neither increase nor decrease the objective.

Consider now the compatibility of equations \eqref{optimalitycondn} and \eqref{basiscondn}. Of course, they are easily compatible if a point in the basis is an endpoint, so $x_k = 0$ or $x_k = 1$: in that case we can locally ensure equation \eqref{optimalitycondn} by simply having $\partial_x \sigma^J(0) < 0$ or $\partial_x \sigma^J(1) > 0$. But compatibility is much less natural for any interior point, where we need every `automatic' zero at the basis points to become a \emph{double zero} of $\sigma^J(x)$.

The natural appearance of such double zeroes is a deep property of continuous linear programs. It is the main distinguishing feature with respect to an ordinary linear program with a discrete set of possible basis vectors.

\begin{figure}[!htbp]
\centering
\begin{tikzpicture}[scale=1.1]
  \draw[->] (0,0)--(9,0) node[right]{$x$};
  \draw[->] (0,-2)--(0,1.0) node[above]{$\sigma^J(x)$};
  \draw[dashed,gray] (0,0)--(9,0);
  \draw[thick, primaryBlue, smooth, samples=120, domain=0.5:8.0]
    plot (\x, {-1.2 * (1 - exp(-0.6*(\x-2.0)*(\x-2.0)))
                       * (1 - exp(-0.9*(\x-4.1)*(\x-4.1)))
                       * (1 - exp(-0.6*(\x-6.2)*(\x-6.2)))});
  \filldraw[accentGold] (1.82,-0.023) circle (1.6pt);
  \filldraw[accentGold] (2.18,-0.023) circle (1.6pt);
  \filldraw[accentGold] (4.1,0) circle (1.8pt);
  \filldraw[accentGold] (6.02,-0.023) circle (1.6pt);
  \filldraw[accentGold] (6.38,-0.023) circle (1.6pt);
  \draw[<->, accentGold] (1.82,0.18)--(2.18,0.18); \node[accentGold] at (2.0,0.36){\small $2h_1$};
  \draw[<->, accentGold] (6.02,0.18)--(6.38,0.18); \node[accentGold] at (6.2,0.36){\small $2h_2$};
  \node[primaryBlue] at (4.0,-1.35){\small $\sigma^J<0$ almost everywhere};
\end{tikzpicture}
\caption{The near-convergence geometry. Near the optimum $\sigma^J(x)$ is negative almost everywhere and only touches zero tangentially at the extremal points. The two outer double zeroes are approached by pairs of basis points with half-widths $h_i\to0$, while the middle double zero is represented by a single isolated basis point.}
\label{fig:pairs}
\end{figure}
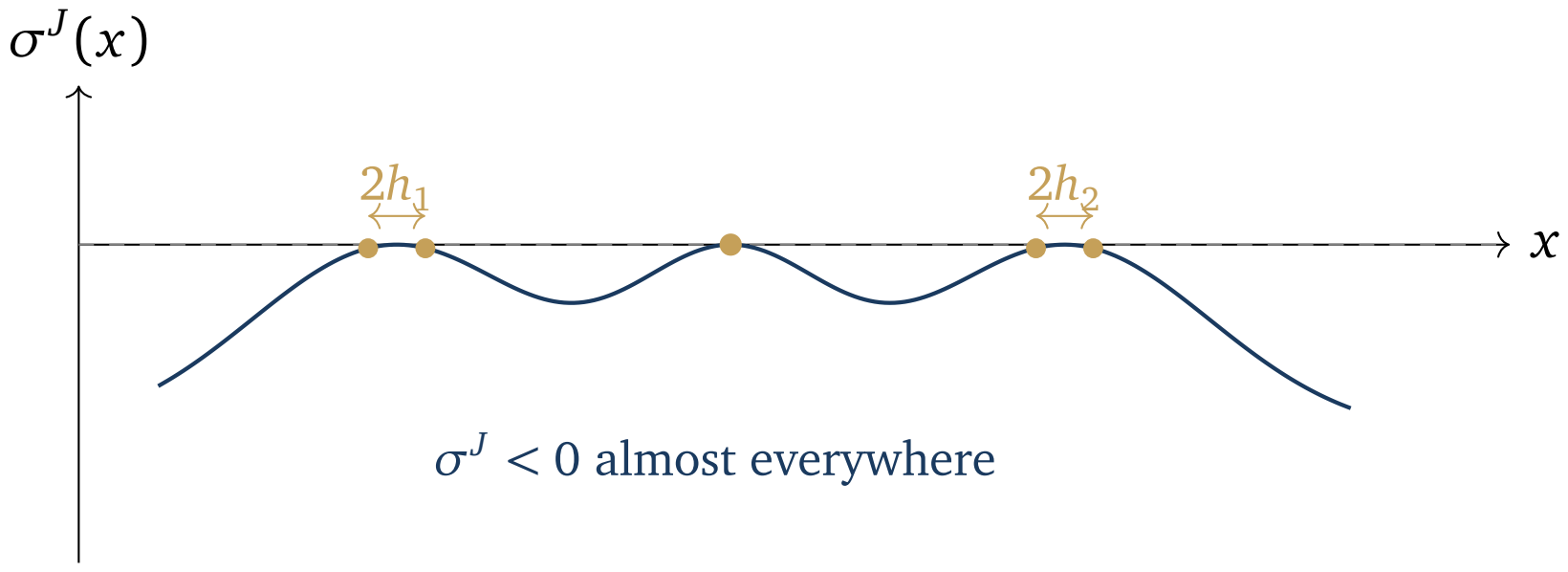

In the numerical conformal bootstrap $\sigma^J(x)$ is of course the action of the so-called extremal functional \cite{Poland:2010wg,el-showkBootstrappingConformalField2013} on the conformal blocks, up to an overall sign. The functional components themselves, which are the solution of the dual program, are given by the vector $P^{-T} \xi$; we explain this in our appendix \ref{app:duality} on duality.

\subsubsection*{Pairing and numerical instabilities}
In practice the double zeroes arise in one of two ways as the algorithm progresses. The first is via \emph{pairing} where two basis points, so two simple zeroes, continue to approach each other as we move towards optimality. But for any such two points pairing up it must be the case that the associated two columns in $P$ become nearly identical. The associated near-degeneracy of $P$ means that solving the linear constraint to obtain $\lambda = - P^{-1} q$ becomes \emph{numerically unstable}. In fact, these degeneracies at optimality are an intrinsic feature in this class of optimization problems. They are particularly manifest in any of its primal-dual formulations, where one obtains conditions of the schematic form $X Y = 0$ with $X,Y \succeq 0$. 

It is interesting to note that the elements of the $\lambda$ vector themselves do not normally diverge at optimality. The specific way $P$ degenerates is therefore highly fine-tuned to the problem at hand: since the elements of $P^{-1}$ become very large, there must exist drastic cancellations in the computation of $P^{-1} q$ as compared to $P^{-1} v$ for any other vector $v$. Our algorithm is special in the sense that the appearance of the degeneracies is extremely simple to understand.

We will discuss some other strategies of dealing with the numerical instabilities in subsection~\ref{subsec:dynamic}.

\subsubsection*{Isolated double zeroes and algorithmic instabilities}
Interestingly, in our numerical experiments we found that not all the (non-endpoint) $x_k$ pair up like this. Instead, a substantial fraction will consist of isolated interior points even when our algorithm terminates. In that case the function $\sigma^J(x)$ has a nearby positive local maximum. As the algorithm progresses this local maximum and the basis point approach each other, and eventually merge to form a double zero at strict optimality.

This second mechanism brings about its own difficulties. As we mentioned, the pairing mechanism leads to numerical instabilities but otherwise appears to be a rather robust way to guide $\sigma^J(x)$ into a function with only double zeroes. Instead, the points that do not pair up tend to hop around more and at least intuitively speaking it seems more difficult to `push down' $\sigma^J(x)$ in their vicinity. In our algorithm this problem is mitigated by the Newton points described below, which ensure rapid convergence near optimality for both mechanisms.

Finally, we note that the distinction between paired up points and isolated double zeroes becomes meaningless at strict optimality. At that point all that matters are the double zeroes of $\sigma^J(x)$, which are fine-tuned such that a single vector at each of them (plus endpoint vectors with $x_k = 0$ or $x_k = 1$) suffices to solve the degenerate linear system.

\subsection{The candidate points search}
\label{subsec:twostep}
In this subsection we will explain the candidate point search, represented by the second box in figure \ref{fig:two_steps}. Our main job will be to find, among the infinitely many possible points, a finite set of promising points which can improve the objective while maintaining feasibility. In our algorithm the candidates fall into three different categories.

\subsubsection*{Candidates I: Constant vectors}
For some $J \in \cJ$ it might be the case that all the elements of $p^{J}$ are of degree zero, in other words the polynomial vector is actually a constant vector. In those cases the value of $x$ has no meaning, so $\xi^{J}$ must also be constant and therefore so is $\sigma^J$.

At every step of the algorithm these degree zero vectors $p^J$ can be either in the basis or not. If it is not then we will add the vector as a candidate if $\sigma^J > 0$ and discard it otherwise.\footnote{In the current version of \texttt{SPLP} we actually did not implement the check $\sigma^J > 0$ and instead propose all constant vectors not in the basis as candidate points. Of course, points with $\sigma^J < 0$ are unlikely to get chosen to enter the basis by the simplex algorithm, and so one may expect our omission to yield a small performance hit. In our benchmark problems the difference is entirely negligible, since they only have a single constant vector.}

As we just discussed, the vectors in the basis obey $\sigma^{J_k} = 0$ and therefore should never be included in a list of vectors that obey $\sigma^J > 0$. Numerically this is difficult to enforce, so instead we simply verify that any constant vectors that we add as candidate vectors are not already in the basis. For this reason the constant vectors are modeled by a different data structure in \texttt{SPLP}.

\subsubsection*{Candidates II: Local maxima}
For all other values of $J \in \cJ$ the function $\sigma^J(x)$ is a non-constant polynomial. We can therefore easily calculate all its positive local maxima, and we add those as candidate points. We likewise add the endpoints $x = 0, 1$ if $\sigma^J(\cdot)$ is positive on these points. This yields all the candidates of type II.

To find the local maxima in practice we currently compute the real roots of the derivative $\frac{d}{dx} \sigma^J(x)$ in $[0,1]$ and keep only those where $\sigma^J(x) > 0$. This procedure may of course also yield some local minima among the candidate points, and in the current version of the code we do not bother to filter them out. Among the many algorithms for finding polynomial roots, we opted for a standard bracketing strategy using Descartes' rule of signs and a Bernstein basis; we review the details in appendix~\ref{app:bernstein}.

Notice that the local maxima do not necessarily give the greatest improvement of the objective. Indeed, the actual improvement of the objective is given by $\hat \lambda \sigma^{\hat J}(\hat x)$ as we wrote around equation \eqref{lambdasigma}, but we search for points that maximize just $\sigma^{\hat J}(\hat x)$. Unfortunately we can only determine $\hat \lambda$ by carrying out the pivoting operation, an operation that is too costly to carry out for every possible point $(\hat J, \hat x)$. We therefore do not a priori know which points will improve the objective the most. We pick the local maxima as our best guess.

\subsubsection*{Candidates III: Newton points}
Experimentally and theoretically, convergence to the optimal value by including only the local maxima is linear at best. We can do substantially better by computing the candidate points corresponding to a Newton step.

To lighten the notation we will drop the superscript $J$ and introduce the notation $P'$ and $P''$ for the matrices whose columns are $p'(x_k)$ and $p''(x_k)$, respectively. The fundamental constraint equation \eqref{linearconstraint} then implies that:
\begin{equation}
    \frac{\partial \lambda_k}{\partial x_m} =- (P^{-1} P')_{k,m} \lambda_m \,,
\end{equation}
and the second derivative is then easily computed to be
\begin{equation}
    \frac{\partial^2 \lambda_k}{\partial x_m \partial x_n} = \left[ (P^{-1} P')_{k,n} (P^{-1} P')_{n,m} \lambda_m + (m \leftrightarrow n)\right] - (P^{-1} P'')_{k,m} \lambda_m \delta_{m,n} \,.
\end{equation}
The first- and second-order changes in the objective
\begin{equation}
    c = \sum_k \xi(x_k) \lambda_k
\end{equation}
are therefore given by
\begin{equation}
    \begin{split}
    \frac{\partial c}{\partial x_m} &= \sigma'(x_m) \lambda_m\\
    \frac{\partial^2 c}{\partial x_m \partial x_n} &=  \sigma''(x_m) \lambda_m \delta_{m,n} - \left[ \sigma'(x_m) (P^{-1} P')_{m,n} \lambda_n + (m \leftrightarrow n)\right] \,.
    \end{split}
\end{equation}
We use these expansions to compute a standard Newton step $\delta x$ towards the estimated stationary point of $c$ when viewed as a function of the $x_k$ variables only. More precisely, we truncate the gradient vector and the Hessian matrix to include only the `movable' points. Constant vectors (which have no continuous coordinate) are of course always kept non-movable.\footnote{During the feasibility search described in subsection \ref{subsec:furtherdetails} there exist basis points with $\lambda_k < 0$. We also declared these to be non-movable.} Among the remaining polynomial basis points, we declare the movable ones to be (i)  interior points with $0 < x_k < 1$, (ii) endpoints at $x_k = 0$ with $\sigma'(0) > 0$ and $\sigma''(0) < 0$, and (iii) endpoints at $x_k = 1$ with $\sigma'(1) < 0$ and $\sigma''(1) < 0$.

From the resulting displacements $\delta x_k$, we construct candidate positions as follows. For each movable point, if the updated position $x_k + \delta x_k$ lies in $(0,1)$, we add it directly as a candidate point. If instead $x_k + \delta x_k$ overshoots the unit interval, we do not simply discard it; rather, we take half of the maximum allowed step toward the boundary it tried to cross, taking either $x_k/2$ when $\delta x_k < 0$ or $x_k + (1 - x_k)/2$ when $\delta x_k > 0$ as the candidate. An endpoint at $x_k = 0$ or $x_k = 1$ whose Newton step leaves $(0,1)$ is simply discarded.\footnote{Our current version of \texttt{SPLP.jl} also discards the Newton candidate points with $|\delta x_k|$ smaller than $d_\text{min}/10$, but only in the initial stages when no two basis points (of the same spin) are closer than $10^{-5}$. This experimental change affected performance only very minimally.}

We stress that we do not outright take the Newton step: we just compute new positions for all the movable points, and let the simplex algorithm decide which of these positions will actually enter the basis.

In the future it will be important to provide a more solid theoretical foundation behind the Newton step. The issue here is that the Hessian matrix is not negative definite, and even arbitrarily close to optimality it has both positive and negative eigenvalues. Furthermore, at the optimal point itself it becomes singular because of the aforementioned phenomenon that points tend to form degenerate pairs. These singularities however completely cancel out in the Newton step, which remains finite. Experimentally we observe that including the Newton points leads to the expected near-quadratic convergence towards optimality.

\subsection{The simplex algorithm}
\label{subsec:simplex}
The previous subsection explained how the $M$ candidate points are determined. Once we have a finite set of $N+M$ basis and candidate points we are back to a vanilla linear program, which we decided to solve using the simplex algorithm. This algorithm is very well-known, see for example \cite{nocedal2006numerical}, so we will content ourselves by saying that it is simply a series of pivot operations described in subsection \ref{subsec:pivot}. As we discussed in that subsection, each pivot improves the objective if $\sigma^{\hat J}(\hat x) > 0$, with $(\hat J, \hat x)$ the new point that gets added to the basis. The simplex algorithm therefore naturally terminates: this happens if all the points $(J_k, x_k)$ that are not in the basis have $\sigma^{J_k}(x_k) \leq 0$, which is a discretized version of the global optimality condition of equation \eqref{optimalitycondn}.

In the remainder of this subsection we detail two technical aspects of our simplex implementation.

\subsubsection*{Simplex pivoting rule}
An essential component of the simplex algorithm is selecting \emph{which} of the candidate points with $\sigma^{J_k}(x_k) > 0$ gets to enter the basis at each iteration. Although the simplex algorithm will always terminate eventually (on a non-degenerate problem), making the right choice can drastically reduce its runtime. There are various well-known rules for choosing the entering variable. For example, Bland's rule stipulates to always pick the \emph{first} point with $\sigma^{J_k}(x_k) > 0$, and Dantzig's rule says to pick the point for which $\sigma^{J_k}(x_k)$ is the \emph{largest}. (The choice to include the local maxima among the candidate points discussed in subsection \ref{subsec:twostep} can be seen as a continuum version of Dantzig's rule.)

We have opted to use so-called \emph{Devex pricing} to select the entering column. This algorithm was introduced in 1973 \cite{harrisPivotSelection1973}, and it is known to be fast and not too computationally expensive. We describe it in detail in appendix~\ref{app:devex}.\footnote{The Devex pricing works best if the columns for each of the (basis and candidate) points have roughly the same norm. In \texttt{SPLP} we therefore divide each column by its largest entry (in absolute value) before launching the simplex algorithm. We then adjust the objective accordingly so the rescaling does not affect the final result, which is the selection of the $N$ best basis points.}

\subsubsection*{Eta updates}
From the discussion in section \ref{subsec:pivot} we see that at every pivoting step we need to compute, among other things, both the column vector $\lambda = - P^{-1} q$ and the row vector $\xi^T P^{-1}$. The canonical way to do so is via an LU decomposition of $P$. This however has an $O(N^3)$ computational cost and becomes prohibitively expensive at large $N$. Fortunately there is a much faster way via so-called \emph{eta updates}, which exploit the fact that at every pivoting step only a single column of $P$ gets modified.

Suppose we have an LU decomposition of $P$, so we can solve the two linear systems at a cost of $O(N^2)$. Now let us say that column $k$ of $P$ gets replaced by a new vector $\hat p_k$ to yield a new matrix $P_\text{new}$. Then we can write
\begin{equation}
    P_\text{new} = P E_{(k)}, \qquad E_{(k)}\colonequals I+(u-e_k)e_k^T, \qquad u \colonequals P^{-1} \hat p_k\,,
\end{equation}
with $e_k$ the vector whose $k$'th element equals 1 and whose other elements are zero. The matrix $E_{(k)}$, which is a rank one update away from the identity matrix, is called an eta matrix. Its inverse is easily found using the Sherman-Morrison formula, leading to the update formula
\begin{equation}
    d \colonequals P^{-1} b \qquad \Rightarrow \qquad d_\text{new} = P_\text{new}^{-1} b = d - (u - e_k) \frac{e_k^T d}{e_k^T u} \,.
\end{equation}
The expression on the right-hand side is $O(N)$, but it requires the computation of $u$, which is $O(N^2)$ given an LU decomposition of $P$. In any case it is significantly faster than the $O(N^3)$ computations needed to factorize $P_\text{new}$.

After iterating the eta update $t$ times we get a matrix of the form $P E_{(k_1)}\cdots E_{(k_t)}$, again with the LU decomposition of $P$ supposed to be known. Subsequent solves can store an array of values of $u$ and apply a chain of eta updates to yield a drastic speedup compared to the naive method.

As the chain grows, applying it becomes increasingly expensive and numerical errors can accumulate. We therefore periodically refresh the LU factorization and reset the eta update chain. In \texttt{SPLP} the maximum length of the eta chain is given by the user-defined parameter \texttt{simplex\_renew\_lu}. In addition we keep track of the accuracy of the eta updates, and also trigger a reset if it falls below the user-defined parameter \texttt{simplex\_renew\_lu\_prec}. We describe these parameters in some more detail below.

\subsection{Further details of the algorithm}
\label{subsec:furtherdetails}
In this subsection we discuss two other important aspects of the algorithm.

\subsubsection*{Feasibility search}
In the initial stages of the algorithm not all $\lambda_k$ might be positive. In that case we operate in \emph{feasibility mode}, implementing a feasibility search by modifying the objective to
\begin{equation}
    \max\,\,  \sum_k \zeta^{J_k}(x_k) \theta(-\lambda_k) \lambda_k\,,
\end{equation}
with $\theta(\cdot)$ the Heaviside step function. Here the weights $\zeta^{J_k}(x_k)$ need to be strictly positive, and can otherwise be chosen arbitrarily. Experimentally we obtained adequate performance by setting it equal to the largest component of the vector $p^{J_k}(x_k)$, that is
\begin{equation}
    \zeta^{J_k}(x_k) = \max_{i = 1, \ldots, N} |p^{J_k}(x_k)_i|\,.
\end{equation}
As soon as all the $\lambda_k$ are positive we enter \emph{normal mode}, switching the objective back to its actual, user-defined value.

As we will see in section \ref{sec:performance}, the feasibility search typically takes about one third to one half of the total computational time. Of course in certain cases finding a feasible point is part of the difficulty of the problem, for example in the numerical bootstrap when we maximize an OPE coefficient with very strict gap assumptions. But in other cases it might be more straightforward, and in such cases it would be great to have a faster algorithm for finding a feasible point.

\subsubsection*{Termination criterion}
It is natural to terminate the algorithm if we are effectively in the basin of attraction of the Newton step, that is if convergence becomes truly quadratic. This is simple to observe, in two ways. First, the simplex algorithm accepts essentially all of the Newton candidate points of type III into the new basis, and almost none of the points of types I and II. Second, the objective suddenly stabilizes rapidly with near-quadratic convergence.

We decided to use the stabilization of the objective as our termination criterion. More precisely, we terminate when the change in the objective between two iterations becomes extremely small:
\begin{equation}
    \label{termination}
    \left| \delta_{\text{iteration}} \left( \sum_k \xi^{J_k}(x_k) \lambda_k \right) \right| < \epsilon_\text{term}\,,
\end{equation}
for $\epsilon_\text{term}$ some small number chosen by the user. In the code the corresponding parameter is called \texttt{terminate\_threshold}.\footnote{Termination can also occur in feasibility mode, since in the code we apply this test also to the modified feasibility objective described above. This is deliberate: if $\epsilon_\text{term}$ is chosen sufficiently small then this happens if and only if the PLP was not feasible in the first place.}

For the problems we studied this qualitative change in behavior occurred generally when the objective was within about $10^{-10}-10^{-13}$ from its optimal value. We therefore chose a default value of \texttt{terminate\_threshold} of $10^{-30}$. Of course, given the quadratic convergence one might change this to a much smaller value, say $10^{-100}$, at the expense of only a few iterations more.

Another potential termination criterion is of course equation \eqref{optimalitycondn}, so the demand that $\sigma^J(x)\leq 0$ for all possible values of $J$ and $x$. We were less successful with this termination criterion in our numerical tests, since in practice it is never actually realized and one needs to decide on a suitable tolerance. Unfortunately $\sigma^J(x)$ does not have a natural scale (unlike the objective which is a physical number) and therefore may vary drastically from one problem to the next. Instead of tediously trying to find a suitable tolerance for each problem separately we decided to change the termination criterion to that of equation \eqref{termination}.

\subsection{Variable precision}
\label{subsec:dynamic}
Up to this point we have treated all linear-algebra operations as exact, yet in finite-precision arithmetic the final stage of the algorithm faces a severe conditioning problem caused by close pairs of basis points. Recall from section~\ref{subsec:optimal} that while some interior double zeroes of $\sigma^J(x)$ are approached by isolated basis points, many are formed by two basis points in the same family $J$ closing in on each other. Write the positions of such a close pair as $x_- = c - h$ and $x_+ = c + h$, with midpoint $c$ and half-separation $h > 0$. As $h \to 0$, the corresponding columns $p_\pm = p^J(c \pm h)$ of the basis matrix $P$ become nearly collinear, making $P$ increasingly ill-conditioned.

At first sight, it seems that this near-degeneracy could be cured analytically without resorting to high-precision arithmetic, simply by replacing the two nearly identical columns of each close pair with their average and finite difference,
\begin{equation}
    a=\frac{p_-+p_+}{2}, \qquad d=\frac{p_+-p_-}{2h} \,,
\end{equation}
which remain linearly independent as $h \to 0$ (approaching $p^J(c)$ and $(p^J)'(c)$). Rewriting the pair's contribution as $\lambda_- p_- + \lambda_+ p_+ = z_1 a + z_2 d$ replaces the weights $\lambda_\pm$ in the coefficient vector $\lambda$ by $z_1 = \lambda_- + \lambda_+$ and $z_2 = h(\lambda_+ - \lambda_-)$.

The transformed basis is well conditioned, and we can solve for $z$ at relatively low precision. But there is no free lunch: the positivity condition $\lambda_{\pm} \geq 0$ is obscured in the transformed basis, and at some stage we must recover the original weights via
\begin{equation}
    \lambda_- = \frac{z_1}{2}-\frac{z_2}{2h}, \qquad
    \lambda_+ = \frac{z_1}{2}+\frac{z_2}{2h} \,.
\end{equation}
How much of the accuracy gained in solving for $z$ survives this last step? For any perturbation $\delta z = (\delta z_1, \delta z_2)$ of the pair $z = (z_1, z_2)$, we have $\lVert\delta \lambda\rVert = \sqrt{h^2\delta z_1^2 + \delta z_2^2}/(\sqrt{2}\,h)$ and $\lVert\lambda\rVert = \sqrt{h^2 z_1^2 + z_2^2}/(\sqrt{2}\,h)$, so the relative error is amplified by the exact ratio
\begin{equation}
    \frac{\lVert\delta \lambda\rVert/\lVert\lambda\rVert}{\lVert\delta z\rVert/\lVert z\rVert}
    = \sqrt{\frac{h^2 \delta z_1^2 + \delta z_2^2}{\delta z_1^2 + \delta z_2^2}} \, \frac{\sqrt{z_1^2+z_2^2}}{\sqrt{h^2z_1^2+z_2^2}} \,.
\end{equation}
For a feasible basis, both weights are non-negative, so their difference in absolute value is at most their sum:
\begin{equation}
    |z_2|=h|\lambda_+-\lambda_-|\le h(\lambda_++\lambda_-)=h z_1 \,.
\end{equation}
For any pair with nonzero total weight $z_1$, the second factor in the error ratio is therefore at least $1/(\sqrt{2}\,h)$. Meanwhile, because $z_1$ and $z_2$ are obtained together with the remaining $O(1)$ weights from a coupled $N \times N$ linear solve (in which the small value $z_2 = O(h z_1)$ arises from cancellations among $O(1)$ terms), floating-point roundoff generically produces absolute errors $|\delta z_1|$ and $|\delta z_2|$ of comparable magnitude, making the first factor $O(1)$.\footnote{Even if one avoids transforming back to $\lambda_\pm$ and tests positivity directly via $|z_2| \le h z_1$, an absolute rounding error $|\delta z_2| \sim \epsilon z_1$ blurs the feasible interval $[-h z_1, h z_1]$ by the same relative amount $\sim \epsilon/h$.} Recovering the individual weights thus \emph{generically} amplifies the relative error by a factor of order $1/h$. This shows that positivity prevents the pair degeneracy from being cured by a naive coordinate transform: the demand for high precision near optimality is intrinsic to the problem.

The question is then how to implement high precision economically. One might hope to do better by exploiting the pair structure, for instance by applying high precision selectively to close pairs. However, near convergence a large fraction of the basis is occupied by pairs, so a pairwise scheme would perform most of the linear algebra at high precision anyway, at the cost of considerable bookkeeping. We therefore work directly in the original basis $P$ with a uniform, \emph{dynamic} working precision, starting at low precision and raising it only as closing pairs make this necessary. 

To do so, we first need a trigger to detect numerical instabilities. All computations involving $P^{-1}$ suffer from the ill-conditioned basis, and the most sensitive ones come from the Newton step. Indeed, the coefficients $\lambda=-P^{-1}q$ remain finite as $h\to0$, thanks to the fine-tuned cancellation discussed in section~\ref{subsec:optimal}, but the matrix $Y=P^{-1}P'$ entering the Newton step enjoys no such cancellation. In the notation of the pair transform, $P^{-1}p_\pm=e_\pm$ implies $P^{-1}d=(e_+-e_-)/(2h)$, and since $p'(c\pm h)=d+O(h)$, the corresponding entries of $Y$ grow like $1/h$.\footnote{As we mentioned before, these divergences eventually cancel out and the actual Newton step remains finite.} Rounding errors in $Y$ are therefore amplified by the full ill-conditioning of the basis instead of being suppressed by cancellation. An efficient strategy is therefore to use this as a diagnostic, and increase the precision before the Newton step fails by monitoring the relative errors in $Y$. We perform this diagnostic using one step of iterative refinement:\footnote{Before computing the LU factorization of $P$ used to solve for $Y$, we divide each row of $P$ and $P'$ by the largest entry (in absolute value) of that row of $P$. This equilibration prevents trivial differences in row normalizations from artificially degrading $Y$. Also note that for the constant vectors the corresponding columns in $P'$ and $Y$ are zero, but these columns are removed from the precision test by replacing $|Y_{ij}|$ by $\max(|Y_{ij}|, 10^{-300})$ in equation \eqref{reldy}.}
\begin{equation}
  Y = P^{-1} P' , \qquad
  R = P Y - P' , \qquad
  \mathrm{d}Y = P^{-1} R ,
\end{equation}
which gives the componentwise relative error estimate (over nonzero entries of $Y$)
\begin{equation}
    \label{reldy}
  \mathrm{rel}\,\mathrm{d}Y = \max_{i,j:\, Y_{ij}\neq 0} \left| \frac{\mathrm{d}Y_{ij}}{Y_{ij}} \right| .
\end{equation} 
Empirically, the numerical instability begins to grow for $\mathrm{rel}\,\mathrm{d}Y \gtrsim 10^{-8}$. We take this as the default for triggering an increase in precision, but the user can adjust the threshold value by changing \texttt{prec\_raise\_threshold}.

In practice \texttt{SPLP} operates as follows. The solver reads the input file at a high precision (\texttt{max\_prec}, 1024 bits by default), and starts by rounding to a low precision (\texttt{prec}, 128 bits by default). Each time the diagnostic is triggered, the precision is increased by 64 bits. The cost of this diagnostic is $O(N^3)$, which is of the same order as the Newton step itself. Since the time consumed by a Newton step is only a small fraction of that required by the simplex method, the cost we pay for implementing the precision check is acceptable.

\section{Technical implementation}
This section discusses the implementation of our algorithm in \texttt{SPLP} and serves as a concise user manual for running the solver.

\subsection{Julia repository and Arb}
\label{subsec:arb}
As we mentioned in the introduction, we have implemented our algorithm in \texttt{SPLP}, a Solver for Polynomial Linear Programs, written in \texttt{Julia}. AI assistance has been minimal, and the code is meant to be readable and can hopefully easily be adapted, either for solving related but slightly different problems or for further experimentation. Although it was initially meant to simply demonstrate the feasibility of our algorithm and test its performance, we believe that our code is sufficiently efficient that \texttt{SPLP} can also be used ``in production''.

The current version of \texttt{SPLP} contains 1,215 lines of code (1,695 lines including comments and whitespace) spread over 9 files. Besides the standard libraries \texttt{Dates}, \texttt{LinearAlgebra} and \texttt{Printf}, it only depends on the external packages \texttt{Arblib}, \texttt{Polynomials}, \texttt{JSON}, \texttt{ArgParse} and \texttt{PrettyPrinting}.

For experts we provide some technical details on the dependencies of \texttt{SPLP} for the arbitrary precision linear algebra. In early versions we used Julia's built-in BigFloat type but the underlying MPFR / GMP libraries are not optimized for fast linear algebra. We therefore switched to \texttt{Arb} \cite{Johansson2017arb}, a highly specialized C library which is now part of \texttt{FLINT} \cite{FLINT}, and whose functions are callable transparently using the very nice Julia package \texttt{Arblib} \cite{Arblib_jl}. Switching to \texttt{Arb} offered an easy factor two speedup and much better scaling to large problems. Using \texttt{Arb}'s core methods also avoided unnecessary allocations, thereby significantly reducing both memory usage and time spent on garbage collection.\footnote{We have not tried \texttt{MutableArithmetics.jl} which should reduce the memory footprint for BigFloats, but does not speed up the linear algebra of GMP/MPFR.} Finally, \texttt{Arb} uses ball arithmetic to track the error bound of every number it computes. Unfortunately these error bounds grow very wide for the LU decomposition of $P$, so we used \texttt{Arb}'s so-called midpoint routines which yield an approximate answer with error bounds set to zero. Consequently we could not use \texttt{Arb} balls to estimate global precision loss, leading us to invent the precision diagnostic of equation \eqref{reldy}. On the other hand, \texttt{Arb}'s ball arithmetic does still accurately track the precision lost along the eta update chain, and it is this \texttt{Arb} quantity that we compare against \texttt{simplex\_renew\_lu\_prec} to trigger an early LU refresh.

At the moment \texttt{SPLP} is single-threaded and does not have any parallelization capabilities. In our benchmarks the runtime appears to be ultimately dominated by the simplex linear programming solver. Finding ways to optimize the linear programming solver in particular, and of course \texttt{SPLP} in general, remains a topic for further research.

\subsection{Input of SPLP}
\label{subsec:input}

\texttt{SPLP} is run from the command line as
\begin{verbatim}
    julia splp.jl problem.json [options]
\end{verbatim}
The required positional argument \texttt{problem.json} is a JSON file specifying the polynomial linear program, with all arbitrary-precision numbers written as strings so that they are not truncated to standard floating-point precision when the file is parsed. Besides the polynomial families $J\in\cJ$, \texttt{SPLP} also allows a finite set $\mathcal K$ of constant vectors $p^K$ with constant objectives $\xi^K$, which are treated separately (see `Candidates I' in section~\ref{subsec:twostep}). The input file contains five required objects defining the program, together with an optional object \texttt{initial\_pts}, which we will discuss later. See table \ref{tab:inputfile}.

\begin{table}[!htbp]
    \centering
    \caption{\label{tab:inputfile}Objects contained in the input file.}
    \begin{tabular}{lll}
    \toprule
    object & variable & contents \\
    \midrule
    \texttt{normalization} & $q$ & a size $N$ array \\
    \texttt{constant\_objectives} & $\xi^K$ & a size $|\mathcal K|$ array \\
    \texttt{polynomial\_objectives} & $\xi^J(x)$ & a size $|\cJ|$ array of polynomials \\
    \texttt{constant\_vectors} & $p^K$ & a $|\mathcal K|\times N$ array \\
    \texttt{polynomial\_vectors} & $p^J(x)$ & a $|\cJ|\times N$ array of polynomials \\
    \texttt{initial\_pts} (optional) & --- & initial basis of $N$ points (see below) \\
    \bottomrule
    \end{tabular}
\end{table}

In the input file a polynomial is given by an array of coefficients $[c_0,\ldots,c_d]$ representing $\sum_{k=0}^{d} c_k\,x^k(1-x)^{d-k}$, \emph{i.e.}\ the Bernstein basis of appendix~\ref{app:bernstein} without the binomial factors. By the compactification of section~\ref{subsec:setup}, the $c_k$ are just the monomial coefficients of the original polynomial in the uncompactified variable $\Delta = x/(1-x) \in [0,\infty)$, so no change of variable is needed when generating input files for conformal bootstrap problems. When reading the file, \texttt{SPLP} pads the coefficient arrays within each family $J$ with trailing zeros to a common degree $d_J$. The entire input file is parsed at the precision set by the parameter \texttt{max\_prec}, so the numbers in the file should be generated with at least that many bits of precision.

The solver's parameters and runtime behavior can be controlled through the command-line options listed in table~\ref{tab:params} (also displayed by \texttt{julia splp.jl -{}-help}).
\begin{table}[htbp]
\centering
\caption{\label{tab:params}Command-line options of \texttt{SPLP}.}
\small
\begin{tabular}{llp{7.5cm}}
\toprule
option & default & meaning \\
\midrule
\texttt{-{}-initial\_pts\_file} & none & path to a JSON file specifying the initial basis \\
\texttt{-{}-prec} & 128 & starting working precision (bits); set equal to \texttt{max\_prec} for fixed precision mode \\
\texttt{-{}-max\_prec} & 1024 & maximal working precision (bits); raised in steps of 64 bits up to this limit \\
\texttt{-{}-prec\_raise\_threshold} & $10^{-8}$ & raise precision when the Newton error diagnostic $\mathrm{rel}\,\mathrm{d}Y$ exceeds this value \\
\texttt{-{}-max\_time} & 0 & maximal wall-clock time in seconds (0: no limit) \\
\texttt{-{}-max\_iterations} & 100 & maximal number of solver iterations (0: no limit) \\
\texttt{-{}-terminate\_threshold} & $10^{-30}$ & stopping threshold $\epsilon_\text{term}$ on the per-iteration objective change \texttt{d\_obj}\\
\texttt{-{}-simplex\_renew\_lu} & 20 & maximal eta-update depth before renewing the LU factorization \\
\texttt{-{}-simplex\_renew\_lu\_prec} & 40 & renew the LU factorization when the accuracy drops below this value (bits) \\
\texttt{-{}-checkpoint\_iterations} & 0 & save a checkpoint file every $n$ iterations (0: disabled) \\
\texttt{-{}-final\_checkpoint} & off & flag to save a checkpoint file upon termination \\
\bottomrule
\end{tabular}
\end{table}

\subsubsection*{Initial points}
The user can specify an explicit initial basis, so an initial set of $(J_k, x_k)$ with $k \in \{1, \ldots, N\}$, either in a standalone JSON file passed via \texttt{-{}-initial\_pts\_file}, or directly inside the main input file as the \texttt{initial\_pts} object.
If both are specified then the former takes precedence, so a checkpoint file (see below) can be passed directly as an \texttt{-{}-initial\_pts\_file} for warm-starting.

In both cases, this basis is represented as a JSON object with two required fields:
\begin{itemize}
\item \texttt{sing\_points}: a boolean array of length $|\mathcal K|$, corresponding to the constant (or `singlet') vectors in \texttt{constant\_vectors}. Its $K$-th entry is \texttt{true} if the constant vector $p^K$ is included in the initial basis and \texttt{false} otherwise. If the program has no constant vectors ($|\mathcal K|=0$), this field is an empty array \texttt{[]}.
\item \texttt{poly\_points}: an array of length $|\cJ|$, whose $J$-th entry is an array of strings giving the values $\Delta = x / (1-x)$ of the initial basis points belonging to polynomial family $J$ (or an empty array \texttt{[]} if that family contributes no points). We use the uncompactified coordinate $\Delta \geq 0$ so we can recognize them as scaling dimensions directly (up to a shift given by the gap chosen for the given spin family) in the numerical conformal bootstrap. \texttt{SPLP} parses these strings at precision \texttt{max\_prec} and converts each position to $x=\Delta/(1+\Delta)$ internally.
\end{itemize}

The total number of \texttt{true} entries in \texttt{sing\_points} plus the total number of positions listed across all sub-arrays of \texttt{poly\_points} must equal $N$. If neither \texttt{-{}-initial\_pts\_file} nor \texttt{initial\_pts} is supplied, \texttt{SPLP} generates $N$ points by cycling through the polynomial families and drawing an $x$ uniformly from $[0,1)$ for each point until $N$ points are obtained.

Checkpoints are enabled with \texttt{-{}-final\_checkpoint} or \texttt{-{}-checkpoint\_iterations} (table~\ref{tab:params}), which write the basis to a JSON file named after the input file: \texttt{problem\_}$m$\texttt{.json} at each saved iteration $m$, and \texttt{problem\_final.json} upon termination. The file stores the basis points in the same \texttt{sing\_points} and \texttt{poly\_points} format (converting each $x$ back to $\Delta$). A checkpoint file also contains the corresponding weights $\lambda_k$ for the user's convenience.

The checkpoint file can be passed directly to \texttt{-{}-initial\_pts\_file} to resume a run or warm-start a neighboring problem in a parameter scan; on restart, \texttt{SPLP} ignores the stored weights and recomputes the $\lambda$'s from scratch since this is computationally cheap.\footnote{One downside of storing $\Delta = x/(1-x)$ instead of $x$ is that the point $x = 1$ is now stored as \texttt{"nan"} in \texttt{poly\_points}, and in such (rare) cases the checkpoint file is currently not accepted as a valid \texttt{initial\_pts\_file}. We plan to change this behavior in the future.}

We note that our checkpoint files are very small, since they only need to store the $N$ basis points. This is very different from the checkpointing for \texttt{SDPB} where many matrices need to be stored as well.

\subsection{Output of SPLP}
\label{subsec:output}

Below is an example output of a run.\footnote{For this run the hardware was different from that used for the benchmarks of the next section. Therefore the timings are different from those presented there. All the other columns do not depend on the choice of hardware.}

\begin{Verbatim}[fontsize=\fontsize{6pt}{7.8pt}\selectfont]
Input file: data/max_corr_splp_10.json
Initial points file:
Precision: 128
Max precision: 1024
Precision raise threshold: 1.000e-08
Max iterations: 100
Terminate threshold: 1.000e-30
Simplex renew lu: 20
Simplex renew lu precision: 40
Final checkpoint: false
Checkpoint iterations: 0 (no intermediate checkpoints)
Max time: 3600


Parsing PLP from input file... done.
Parsing initial points from input file... done.

it time        obj (     d_obj) F prec | nc_t = nc_s + nc_m + nc_n -> np_s + np_m + np_n |     Y_rel  | t_m t_n t_s  ss
 1  0.0 -2.708e+06 (-1.147e-29) F  128 |  109 =    1 +   81 +   27 ->    1 +   12 +   11 | 7.712e-32  | 0.0 0.0 0.0  55
 2  0.1 -8.551e+04 (+2.623e+06) F  128 |   83 =    0 +   41 +   42 ->    0 +    8 +   22 | 2.870e-31  | 0.0 0.0 0.0  75
 3  0.1 -2.956e+03 (+8.255e+04) F  128 |  113 =    0 +   65 +   48 ->    0 +   17 +   14 | 1.158e-30  | 0.0 0.0 0.0  53
 4  0.2 -1.488e+03 (+1.467e+03) F  128 |   87 =    0 +   37 +   50 ->    0 +   15 +   18 | 3.617e-29  | 0.0 0.0 0.0  59
 5  0.3 -7.356e+02 (+7.529e+02) F  128 |   80 =    0 +   31 +   49 ->    0 +   14 +   20 | 2.175e-30  | 0.0 0.1 0.0  55
 6  0.4 -3.762e+02 (+3.594e+02) F  128 |   80 =    0 +   31 +   49 ->    0 +   15 +   13 | 3.732e-29  | 0.0 0.0 0.0  54
 7  0.5 -6.817e+01 (+3.080e+02) F  128 |   79 =    0 +   31 +   48 ->    0 +    7 +   16 | 3.752e-29  | 0.0 0.0 0.0  45
 8  0.5 -2.217e+00 (+6.596e+01) F  128 |  118 =    0 +   69 +   49 ->    0 +    8 +   22 | 1.447e-29  | 0.0 0.0 0.0  62
 9  0.6 +1.809e-01 (+2.398e+00) N  128 |  101 =    0 +   50 +   51 ->    0 +   12 +   20 | 5.675e-30  | 0.0 0.0 0.1  87
10  0.8 +2.039e-01 (+2.295e-02) N  128 |   95 =    0 +   42 +   53 ->    0 +   15 +   19 | 1.850e-29  | 0.0 0.0 0.0  69
11  0.8 +2.224e-01 (+1.858e-02) N  128 |  123 =    0 +   71 +   52 ->    0 +   14 +   18 | 1.315e-30  | 0.0 0.0 0.0  54
12  0.9 +2.313e-01 (+8.836e-03) N  128 |   95 =    0 +   42 +   53 ->    0 +   13 +   25 | 2.255e-27  | 0.0 0.0 0.0  59
13  1.0 +2.348e-01 (+3.481e-03) N  128 |   99 =    0 +   47 +   52 ->    0 +   20 +   15 | 1.003e-28  | 0.0 0.0 0.0  65
14  1.0 +2.357e-01 (+9.134e-04) N  128 |   90 =    0 +   39 +   51 ->    0 +   17 +   12 | 1.736e-29  | 0.0 0.0 0.0  57
15  1.2 +2.359e-01 (+2.655e-04) N  128 |   99 =    0 +   47 +   52 ->    0 +   17 +   12 | 4.357e-29  | 0.0 0.0 0.0  54
16  1.3 +2.363e-01 (+3.387e-04) N  128 |   92 =    0 +   40 +   52 ->    0 +   15 +   11 | 2.065e-29  | 0.0 0.0 0.0  48
17  1.3 +2.365e-01 (+2.009e-04) N  128 |   91 =    0 +   40 +   51 ->    0 +   12 +   15 | 1.677e-29  | 0.0 0.0 0.0  50
18  1.4 +2.367e-01 (+1.765e-04) N  128 |   82 =    0 +   30 +   52 ->    0 +   14 +   18 | 2.821e-29  | 0.0 0.0 0.1  50
19  1.5 +2.367e-01 (+7.628e-05) N  128 |   86 =    0 +   33 +   53 ->    0 +   11 +   18 | 2.698e-26  | 0.0 0.0 0.0  51
20  1.6 +2.367e-01 (+2.179e-05) N  128 |   82 =    0 +   32 +   50 ->    0 +   17 +    7 | 1.466e-28  | 0.0 0.0 0.0  33
21  1.6 +2.368e-01 (+8.064e-06) N  128 |  111 =    0 +   62 +   49 ->    0 +   17 +    9 | 4.073e-27  | 0.0 0.0 0.0  32
22  1.7 +2.368e-01 (+3.826e-06) N  128 |   82 =    0 +   31 +   51 ->    0 +    7 +   29 | 8.909e-28  | 0.0 0.0 0.0  55
23  1.7 +2.368e-01 (+3.795e-06) N  128 |   81 =    0 +   30 +   51 ->    0 +    9 +   20 | 1.524e-24  | 0.0 0.0 0.0  50
24  1.8 +2.368e-01 (+6.408e-07) N  128 |   85 =    0 +   35 +   50 ->    0 +   16 +    7 | 4.049e-24  | 0.0 0.1 0.0  31
25  1.9 +2.368e-01 (+3.514e-07) N  128 |   79 =    0 +   28 +   51 ->    0 +    4 +   28 | 1.967e-25  | 0.0 0.0 0.0  53
26  2.0 +2.368e-01 (+3.426e-07) N  128 |   79 =    0 +   28 +   51 ->    0 +    2 +   43 | 5.795e-24  | 0.0 0.0 0.0  81
27  2.1 +2.368e-01 (+1.886e-08) N  128 |   79 =    0 +   28 +   51 ->    0 +    2 +   42 | 2.692e-22  | 0.0 0.0 0.0  71
28  2.2 +2.368e-01 (+3.399e-11) N  128 |   79 =    0 +   28 +   51 ->    0 +    0 +   46 | 2.923e-17  | 0.0 0.0 0.0  76
29  2.3 +2.368e-01 (+1.535e-15) N  128 |   79 =    0 +   28 +   51 ->    0 +    0 +   48 | 3.070e-08! | 0.0 0.0 0.0  81
30  2.4 +2.368e-01 (+1.842e-22) N  192 |   79 =    0 +   28 +   51 ->    0 +    0 +   50 | 9.179e-18  | 0.2 0.0 0.0 100
31  2.7 +2.368e-01 (+3.409e-35)

Converged to optimality.
Feasible: yes
Objective: [0.236766433978290319885735790413326952763400437523088091858 +/- 3.16e-58]
Wall time: 2.650266170501709
Total iterations: 30
Infeasible iterations: 8
\end{Verbatim}

We see that \texttt{SPLP} prints one line for every iteration, so for every completed loop of figure \ref{fig:two_steps}.
The columns are as follows.
\begin{itemize}
\item[\texttt{it}, \texttt{time}:] iteration number and wall time in seconds.
\item[\texttt{obj}, \texttt{d\_obj}:] objective and its change `delta objective' since the previous iteration. When \texttt{d\_obj} is smaller than \texttt{terminate\_threshold} the algorithm terminates.
\item[\texttt{F/N}:] An \texttt{F} means we are in `Feasibility mode' where some $\lambda_k$ in the basis are negative. In this mode the reported objective is the modified one that we described in subsection \ref{subsec:furtherdetails}. An \texttt{N} means that we are in `Normal mode' with all $\lambda_k \geq 0$ and the objective as provided by the user.
\item[\texttt{prec}:] Precision in bits.
\item[\texttt{nc\_*}:] The total number of candidate points \texttt{nc\_t} is the sum of the number of candidate points for the three types described in subsection \ref{subsec:twostep}. First, \texttt{nc\_s} for the constant or singlet vectors, then \texttt{nc\_m} the vectors for the local maxima, and finally \texttt{nc\_n} for the vectors corresponding to the Newton points. (Note that in this run there is only one singlet vector, which gets included in the basis from the first iteration onwards, so it never needs to be put forward as a candidate again.)
\item[\texttt{np\_*}:] After the simplex algorithm ends we have a new basis. These three columns give the number of points from each category that ended up in the new basis. Typically the total of these three numbers is less than the number of basis vectors, which signifies that some of the old basis vectors remain in the new basis. Note that near the end almost all the accepted points are Newton points and we are essentially taking a full Newton step. (For this run there are 56 points in the basis, but not all of them are `movable' as described in subsection \ref{subsec:twostep}.)
\item[\texttt{Y\_rel}:] Measurement of the numerical error in the computation of $Y$; this is the variable $\mathrm{rel}\,\mathrm{d}Y$ described in subsection~\ref{subsec:dynamic}. When this number is larger than \texttt{prec\_raise\_threshold} we print an exclamation mark `!', as happens here at iteration 29. We then increase the precision by 64 bits for the next iteration, unless we already reached \texttt{max\_prec}.
\item[\texttt{t\_*}:] Wall time in seconds spent on finding the maxima, the Newton points, and for the simplex solver. For complicated bootstrap problems we found that the simplex solver dominates the runtime.
\item[\texttt{ss}:] Number of simplex pivots in this iteration. In the code this number is capped at $2 * \texttt{nc\_t}$. If this number is reached then we print an additional \texttt{*} to warn the user. (In this run this did not occur.) If this happens occasionally then it is harmless, but note that it might artificially deflate \texttt{d\_obj} and so there is a small chance of triggering a premature termination.
\end{itemize}

After termination of the algorithm \texttt{SPLP} prints out a summary with the main findings. The same information is also written to the file \texttt{problem\_out.json}.\footnote{By design, each run \emph{appends} its summary object to \texttt{problem\_out.json} rather than overwriting it, so consecutive runs on the same input file (for instance when resuming from a checkpoint) are preserved in sequence.}
This file stores a JSON object with the following six fields: \texttt{feasible}, \texttt{walltime}, \texttt{objective}, \texttt{total\_iterations}, \texttt{infeasible\_iterations} and \texttt{terminate\_reason}. The last one takes one of the following four values:
\begin{itemize}
    \item \texttt{"Converged to optimality."}
    \item \texttt{"Converged to an infeasible point."}
    \item \texttt{"Max iterations reached."}
    \item \texttt{"Max time reached."}
\end{itemize}

\section{Performance}
\label{sec:performance}
This section evaluates the convergence characteristics and time scaling of \texttt{SPLP} in comparison with \texttt{SDPB}. We investigate the key factors influencing the computational cost of \texttt{SPLP} and analyze how execution time scales with these variables.

\texttt{SDPB} is our benchmark of choice because of its wide use in the numerical conformal bootstrap. It is, however, not optimized for the single-correlator problems studied here. The real test will be to see if \texttt{SPLP} can be extended successfully to the highly demanding multi-correlator problems (often of feasibility type), possibly following the approaches we present in section~\ref{sec:outlook}.

We warn the reader that \emph{all the computations done in this section were done on a single core}. \texttt{SDPB} parallelizes extremely well but the current version of \texttt{SPLP} does not. Single-core computations were therefore necessary to compare the raw computational demand of each algorithm.

The detailed comparisons all come from an Intel MacBook Pro (2.3~GHz 8-core Core~i9, 16~GB RAM).\footnote{We have not checked the memory footprint of each algorithm, but expect that \texttt{SPLP} uses significantly less memory than \texttt{SDPB}.} We used \texttt{SPLP} commit \href{https://gitlab.com/vanrees/polynomial_linear_programming/-/tree/978d22d494060ca5dce05e4e4b73e5cc6c55f1d9}{\texttt{978d22d4}}. The results are compared against \texttt{SDPB} version ``3.1.0-27-gc5bd57e9'', compiled from source.

For both solvers we used the default parameters, with one major exception which is the precision used for \texttt{SDPB}. We set this parameter initially at 128 bits, which was generally too low, and increased it in steps of 64 bits until we obtained a convergent run without errors. The plots then are annotated with the resulting `lowest possible' precision. (This gives somewhat of an advantage to \texttt{SDPB}, since the minimal required precision is normally not known \emph{a priori}.) Other than this, the only parameters we changed were related to checkpointing and total runtime behavior.

\subsection{General duration and convergence path}
\begin{figure}
\centering
\includegraphics[width=7cm]{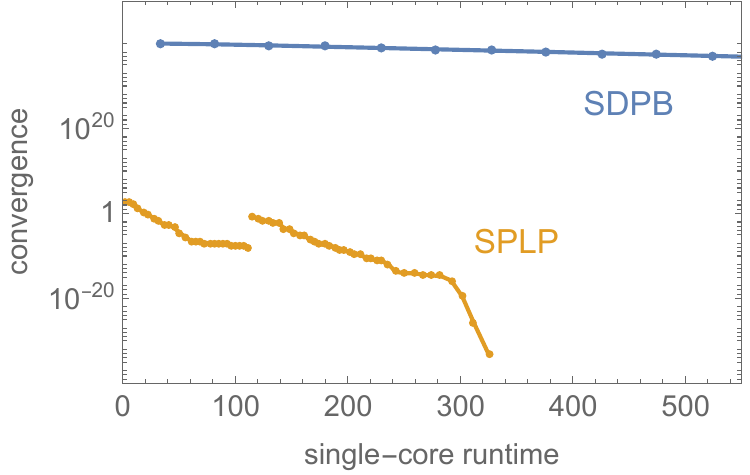}
\includegraphics[width=7cm]{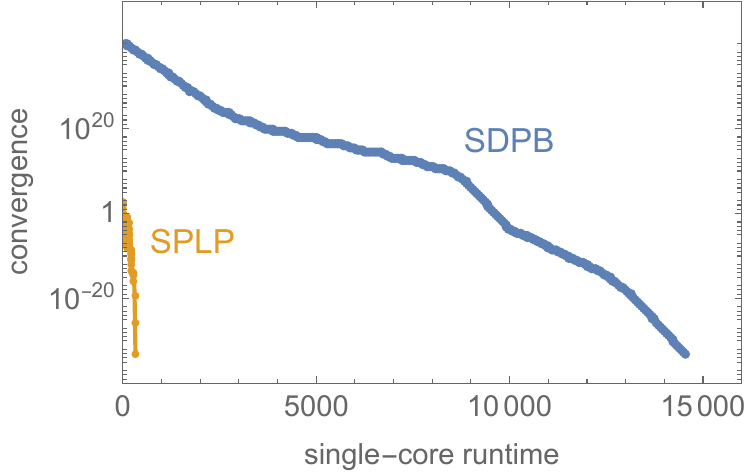}
\caption{\label{fig:convergence}Convergence comparison between \texttt{SPLP} and \texttt{SDPB} for the `Ising' optimization described below at \texttt{nmax} $=18$. Runtimes are given in seconds. The left plot is a zoom of the right plot, with the same vertical axis values. For this run \texttt{SPLP} is about 40 times faster on a single core, but the essential qualitative difference is the extremely rapid convergence near optimality for \texttt{SPLP}.}
\end{figure}

Before discussing detailed benchmarks, we first in figure~\ref{fig:convergence} compare a typical run of \texttt{SPLP} versus one of \texttt{SDPB}, for the 3d Ising stress-tensor optimization at $\texttt{nmax}=18$ described in subsection~\ref{sec:isingbenchmark}. On this representative point \texttt{SPLP} takes $325$ seconds, while the corresponding \texttt{SDPB} run required $14\,542$ seconds. More elaborate timing measurements are given in subsections~\ref{sec:chiralbenchmark} and~\ref{sec:isingbenchmark}; here we focus on the qualitative differences between the two programs.

The two algorithms have visibly different convergence signatures.\footnote{Note that in figure \ref{fig:convergence} the vertical axis, labeled `convergence', means two slightly different things. For \texttt{SPLP} we simply took it to be the difference between the current objective and the final objective. For \texttt{SDPB} we instead report $\mu = \Tr(X Y) / \dim(Y)$. This quantity must reach zero at optimality and is reported by \texttt{SDPB} at every iteration. Other quantities, like the primal and dual objective or their difference (the duality gap), all converge at a similar rate.} For \texttt{SDPB} the error decreases smoothly and steadily over many iterations, but from a very large initial scale and over a long wall-clock time. Near optimality the convergence appears slightly faster than linear, which is the expected behavior for a primal-dual interior point method \cite{wright1997primal,boyd2004convex}.

\texttt{SPLP}, on the other hand, spends about one third of its time finding a feasible solution. In feasibility mode the reported objective is actually just a measure of infeasibility, see subsection~\ref{subsec:furtherdetails}, and unrelated to the user-defined objective. The jump in the plot indicates that a feasible solution has been found. At this point \texttt{SPLP} operates in normal mode and converges towards the optimal value of the true objective. The convergence is initially approximately linear, making it qualitatively similar to \texttt{SDPB}. However, once we are sufficiently close to optimality the convergence rate becomes extremely fast and \texttt{SPLP} rapidly `shuts down' as it hones in on the optimal point.

The rapid convergence near optimality is due to the Newton points. Indeed, here one can observe that almost all the candidate points that are accepted are Newton points, whereas the local maxima points are not used at all. (In the example output above, this corresponds to the zeros under \texttt{np\_m} in the last three iterations.)  This leads to \texttt{SPLP} taking a nearly perfect Newton step at every iteration. It is well-known that Newton methods have asymptotically quadratic convergence \cite{nocedal2006numerical}, and this is what we see in \texttt{SPLP} as well.

In this way, the plot in figure \ref{fig:convergence} highlights the essential message of our paper, which is the significant boost in convergence that can be attained by including Newton points.

\subsection{Setup}
\label{sec:benchmarksetup}
Before turning to the timing benchmarks, we briefly explain how the conformal bootstrap constraints are turned into polynomials and how the resulting polynomial degrees depend on the truncation parameters, which will be essential for interpreting the scaling behavior below. We also describe how we construct the input files and initial bases to make the benchmarks stable and reproducible.

\subsubsection*{Truncation parameters}
Let us explain the three parameters \texttt{nmax}, \texttt{order} and \texttt{keptPoleOrder} that will feature prominently in our discussion of the benchmarks below.

As usual in the numerical bootstrap, the crossing equations are expanded around the crossing-symmetric point $z=\bar z=1/2$, and only a finite set of spins is included. We keep the derivatives $\partial_z^m\partial_{\bar z}^n$ with $m<n$, $m+n$ odd and $m+n\leq\Lambda=2\,\texttt{nmax}-1$. The number of constraints is therefore
\begin{equation}
\label{Nofnmax}
    N=\frac{\texttt{nmax}\,(\texttt{nmax}+1)}{2}\,.
\end{equation}

In addition, we use the rational approximation to the conformal blocks of \cite{Kos:2013tga,Simmons-Duffin:2015qma}. In the standard approximation one first expands the conformal blocks $G_{\Delta}^{(J)}(z,\zb)$ as $r^\Delta$ times a power series in the radial coordinate $r = r(z,\zb)$ of \cite{hogervorstRadialCoordinatesConformal2013} around $r = 0$, up to $r^{\texttt{order}}$. The coefficients of this expansion are rational functions in $\Delta$. In this way we recover polynomials in $\Delta$ for each fixed $J$ after taking up to $\Lambda$ derivatives, evaluating at the point $z = \zb = 1/2$, and factoring out $r^\Delta$ together with a common denominator. Altogether we have the approximate relation that the degree of the polynomials for every fixed $J$ grows like $\#\texttt{nmax} + \# \texttt{order}$ with $\#$ denoting some $O(1)$ coefficient. Increasing \texttt{order} will give a better approximation, but will increase the polynomial degrees.

A refinement called `pole shifting' was proposed in \cite{Kos:2013tga}. Here some factors of the common denominator are discarded, but the coefficients of the polynomial are adjusted in order to maintain an approximation which is uniformly accurate. This introduces a second parameter called \texttt{keptPoleOrder}, and adjusts the degree growth of the polynomials to $\#\texttt{nmax} + \# \texttt{keptPoleOrder}$ at each fixed $J$ (see equation (A.3) of \cite{Simmons-Duffin:2015qma} for the explicit count). If \texttt{keptPoleOrder} is much smaller than \texttt{order} the pole shifting will introduce big errors but the polynomials will have small degree. On the other hand, if \texttt{keptPoleOrder} is equal to \texttt{order} then the pole shifting does nothing.

The degree $d$ of the polynomials enters the two solvers very differently. In \texttt{SDPB}, a polynomial family of degree $d$ gives positive-semidefinite blocks of size about $d/2$ and contributes $d+1$ rows to the Schur complement \cite{Simmons-Duffin:2015qma}. Accumulating this family's contribution to the global Gram matrix costs $O((d+1)N^2)$ operations, so summing over all $|\cJ|$ families requires $O(N^2 |\cJ| d)$ operations to assemble the Gram matrix. Since $|\cJ| d$ is typically much larger than $N$, this is often the dominant cost of \texttt{SDPB}, and it will be the focus of the benchmark analysis below. In \texttt{SPLP}, by contrast, the polynomials enter only when evaluating vectors and finding roots, while the $N \times N$ simplex basis is unaffected by $d$ and $|\cJ|$ (details can be found in section~\ref{sec:complexity}).

\subsubsection*{Inputs and initial points}
The input files are generated with an auxiliary package \texttt{SingleCorrPrograms},\footnote{Freely available at \url{https://gitlab.com/vanrees/singlecorrprograms}.} which is also in use for other projects. All input data were written with 1024 bits of precision.

The generation of input data is a common procedure in the numerical conformal bootstrap, and we did not deviate from standard practice. For \texttt{SPLP}, however, we have to additionally decide on the initial points. We found that randomly choosing points leads to a very ill-conditioned $P$ in the first step, triggering an unnecessary jump in precision. We therefore decided to create a reasonably well-conditioned initial basis as follows. First, for each $J$ we take many uniformly distributed points in $x$. Then, we take the first point to be our first `partial basis', and use a Gram-Schmidt-like search to find the `most orthogonal' point among the other ones, and include it in the partial basis. We then repeat this until we have $N$ points in the partial basis, \emph{i.e.} a full basis.

\subsection{2d correlator maximization}
\label{sec:chiralbenchmark}
Our first benchmark concerns the maximization of the value of a scalar four-point correlator $\<\phi \phi \phi \phi\>$ at the crossing-symmetric point $z = \zb = 1/2$, using the algorithm described in \cite{Paulos:2021jxx}. It is motivated by the relation between boundary correlators and scattering amplitudes in the flat-space limit of AdS~\cite{Paulos:2016fap,Dubovsky:2017cnj,Komatsu:2020sag,vanRees:2022zmr}. There one would like to know whether the amplitude extracted from the correlator remains finite as the external dimension is sent to infinity.

For this benchmark we chose $\Delta_\phi = 5$ and imposed a uniform twist gap $\tau_{\mathrm{gap}} = \sqrt{2}\,\Delta_\phi$. We picked two spacetime dimensions, since the one-dimensional case was analyzed already in \cite{Paulos:2016fap}. 

We ran the benchmarks with \texttt{nmax} in the range 6, 8, 10, \ldots, 30, so $\Lambda = 2\, \texttt{nmax} - 1$ varies from 11 to 59. We set \texttt{keptPoleOrder} equal to \texttt{order} and fixed the latter to 11 for all \texttt{nmax}. Our truncation in spin was such that the number of polynomial families is $|\cJ| = \texttt{nmax} + 6$.

This benchmark is interesting because it approximately isolates the dependence on the number of constraints. With \texttt{order} fixed to 11, the polynomial degree only grows linearly with $\texttt{nmax}$, whereas $N$ grows quadratically with \texttt{nmax}.

\begin{figure}[!htbp]
\centering
\includegraphics[width=7cm]{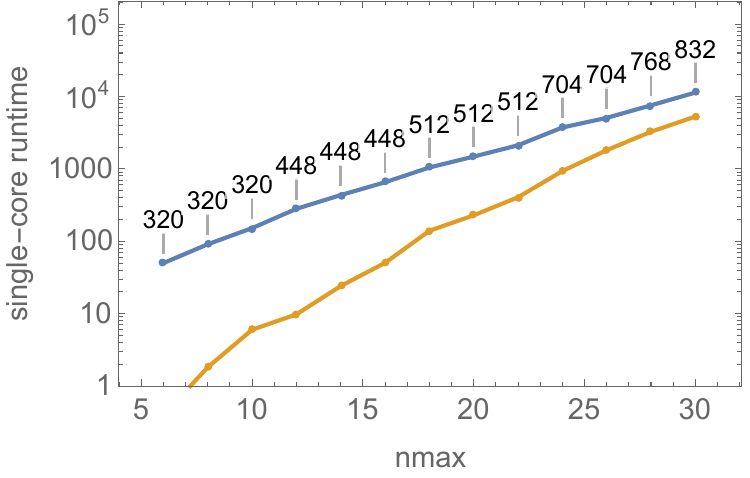}
\includegraphics[width=7cm]{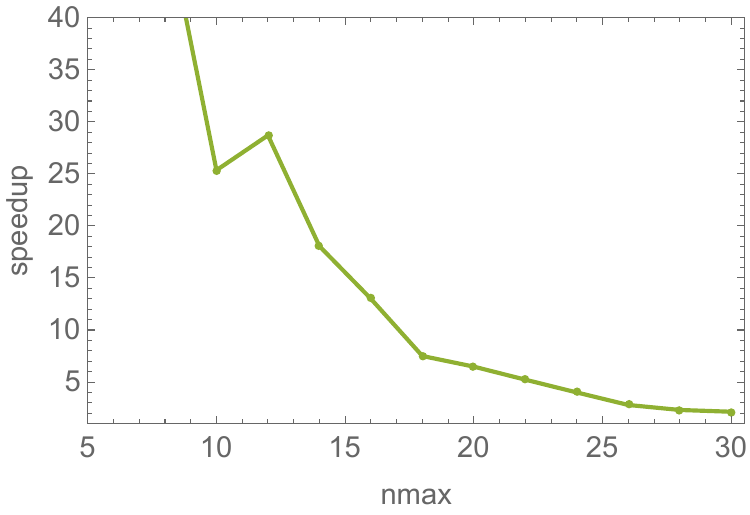}
\caption{Single-core runtimes in seconds for the 2d correlator maximization, on a logarithmic scale, with \texttt{SDPB} in blue and \texttt{SPLP} in orange (left). The numbers next to the \texttt{SDPB} points give the binary precision used by \texttt{SDPB}. The right plot shows the speedup $t_{\mathrm{SDPB}}/t_{\mathrm{SPLP}}$.}
\label{fig:chiraltiming}
\end{figure}

Figure~\ref{fig:chiraltiming} shows the results. We observe that \texttt{SPLP} is uniformly faster than \texttt{SDPB}, but the difference shrinks as we increase \texttt{nmax}. On the semi-logarithmic plot the growth of the runtime for both solvers looks almost exponential. Neither algorithm should however be exponential in $N$, and indeed the slightly decreasing slope of the curves is consistent with this. The present data cannot decide whether the two curves eventually cross, so that \texttt{SDPB} becomes faster at very large $N$.\footnote{Runs at \texttt{nmax} greater than 30 were tried. Unfortunately, with default parameters both solvers run into a bit of trouble: \texttt{SDPB} begins to stall and \texttt{SPLP} increases its precision unnecessarily in the first iteration because of a suboptimal choice of initial points. Both issues are solvable, but the results would not have yielded a benchmark as clean as the one for $\texttt{nmax} \leq 30$.} We return to this question in section~\ref{sec:complexity}.

\subsection{3d Ising stress-tensor OPE coefficient}
\label{sec:isingbenchmark}
The second problem concerns the maximization of the stress-tensor OPE coefficient in a three-dimensional scalar four-point function. We fix $\Delta_\phi=0.518148806$ \cite{Chang:2024whx} and maximize the OPE coefficient of the operator of spin $2$ at $\Delta=3$. We include a small gap in the scalar sector, imposing that primaries other than the identity obey $\Delta\geq1$. The remaining spins obey their unitarity bounds. Conformal blocks are generated with \texttt{scalar\_blocks}~\cite{scalar_blocks}, using the \texttt{nmax}-dependent truncations in table~\ref{tab:isingtruncation}. We consider all the even values of \texttt{nmax} from 6 to 26, which corresponds to $\Lambda$ ranging from 11 to 51 and $N$ from 21 to 351.

\begin{table}[!htbp]
\centering
\small
\caption{Truncation presets for the 3d Ising OPE benchmark. The external dimension is $\Delta_\phi=0.518148806$, the target has $(\Delta,J)=(3,2)$, and the scalar gap is $\Delta_{\min}=1$.}
\label{tab:isingtruncation}
\renewcommand{\arraystretch}{1.18}
\begin{tabular}{c c c l}
\toprule
\texttt{nmax} range & \texttt{order} & \texttt{keptPoleOrder} & Spins \\
\midrule
$\leq6$ & $60$ & $8$ & $0,2,\ldots,20$ \\
$7$--$10$ & $60$ & $14$ & $0,2,\ldots,26$ and $50$ \\
$11$--$14$ & $60$ & $20$ & $0,2,\ldots,50$ \\
$15$--$18$ & $80$ & $32$ & $0,2,\ldots,68$ \\
$19$--$22$ & $90$ & $38$ & $0,2,\ldots,88$ \\
$23$--$26$ & $100$ & $42$ & $0,2,\ldots,108$ \\
\bottomrule
\end{tabular}
\end{table}

\begin{figure}[!htbp]
\centering
\includegraphics[width=7cm]{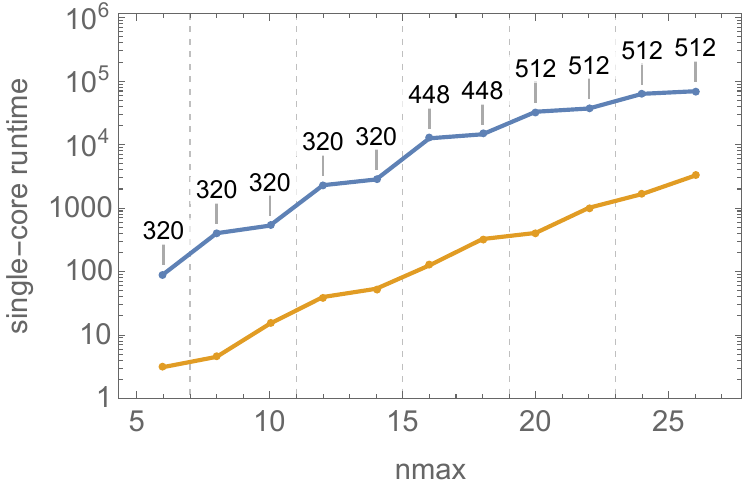}
\includegraphics[width=7cm]{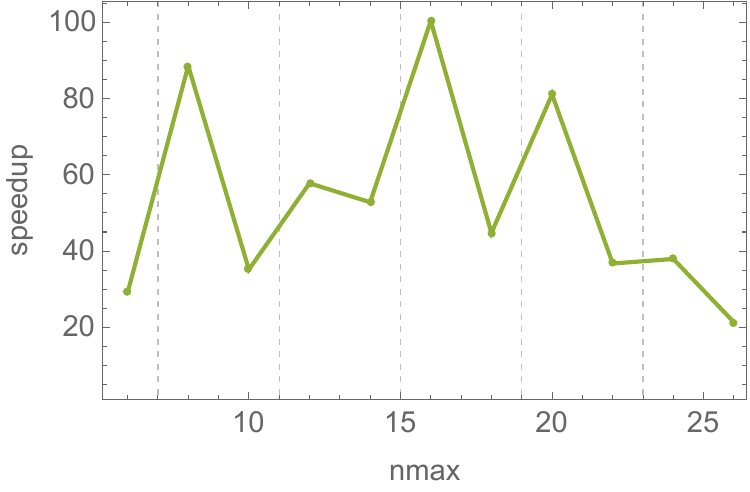}
\caption{Single-core runtimes in seconds for the 3d Ising stress-tensor OPE benchmark, with \texttt{SDPB} in blue and \texttt{SPLP} in orange (left). The numbers next to the \texttt{SDPB} points give the binary precision used by \texttt{SDPB}. The right plot shows the speedup $t_{\mathrm{SDPB}}/t_{\mathrm{SPLP}}$. The dashed vertical lines mark changes in the truncation preset in table~\ref{tab:isingtruncation}.}
\label{fig:isingtiming}
\end{figure}

In this standard benchmark \texttt{SPLP} is faster than \texttt{SDPB} by a factor between about 20 and 100 over the whole range, see figure~\ref{fig:isingtiming}. The speedup oscillates with \texttt{nmax}, which is a direct consequence of the stepwise truncation scheme in table~\ref{tab:isingtruncation}, specifically the stepwise increases in \texttt{keptPoleOrder} and the spin range. As discussed in section~\ref{sec:benchmarksetup}, the $O(N^2 |\cJ| d)$ Gram-matrix assembly dominates for not-too-large $N$, so the runtime of \texttt{SDPB} increases significantly when many families of high-degree polynomials are included, whereas \texttt{SPLP} is much less affected. For a direct comparison, consider the ratio of runtimes between the 3d Ising and 2d correlator benchmarks at $\texttt{nmax} = 16$, where the number of constraints is nearly identical ($N=136$ vs.\ $137$) and \texttt{SDPB} uses $448$ bits of precision in both: the \texttt{SDPB} runtime grows by a factor of $19.2$, whereas the \texttt{SPLP} runtime grows by only $2.5$. The jumps in the speedup plot reflect the same effect. The gray dashed lines mark the values of \texttt{nmax} where the two parameters are increased, and the speedup jumps immediately afterwards. The rises at $\texttt{nmax}=16$ and $20$ also benefit from the precision increases in \texttt{SDPB} ($320\to 448\to 512$ bits). Setting this effect aside, the relative size of the jump gradually decreases from about a factor of $3$ at the beginning ($\texttt{nmax}=8$) to almost no visible increase at $\texttt{nmax}=24$, reflecting both the smaller relative jumps in \texttt{keptPoleOrder} and $|\cJ|$ and the faster growth of \texttt{SPLP}'s $N$-dependent cost. Within each preset, where \texttt{keptPoleOrder} and the spin range are fixed, the speedup of \texttt{SPLP} decreases with \texttt{nmax}, just as in the 2d correlator benchmark.

In typical applications both the spin range and \texttt{keptPoleOrder} are increased together with \texttt{nmax}, and the advantage of \texttt{SPLP} then comes mainly from its insensitivity to $|\cJ|$ and the polynomial degree. Since the higher spins are needed anyway, the size of this advantage depends in particular on how many poles are actually needed at a given $\Lambda$.

\subsubsection*{How many poles are needed?}
In the literature $\texttt{keptPoleOrder}$ is chosen empirically, and it grows roughly linearly with $\Lambda$. For example, \cite{Simmons-Duffin:2015qma} used $\texttt{keptPoleOrder}=14,20,30,40$ for $\Lambda=19,27,35,43$, and \cite{Chester:2019ntu} used $\texttt{keptPoleOrder}=32$ and $40$ at $\Lambda=35$ and $43$. Our presets in table~\ref{tab:isingtruncation} follow the same pattern, with $\texttt{keptPoleOrder}\approx(0.75\text{--}0.9)\,\Lambda$.

Moreover, \cite{Chang:2024whx} found that at high derivative order pole shifting was not accurate enough. Making it accurate required a significantly larger $\texttt{keptPoleOrder}$, at the price of higher degrees and worse numerical stability. Instead, they approximate the blocks by interpolating polynomials with optimally chosen nodes \cite{Chang:2025interpolation}, which gives much more accurate approximations at lower degree. If such methods reduce the degree needed at a given $\Lambda$, the advantage of \texttt{SPLP} at large \texttt{nmax} decreases accordingly.

\subsection{Complexity estimates}
\label{sec:complexity}

The aim of this subsection is to estimate how the runtimes of \texttt{SPLP} and \texttt{SDPB} grow with the number of constraints $N$ (and a few other parameters) and to compare our estimates with the experimental results.

In each outer iteration, \texttt{SPLP} searches for local maxima by Bernstein subdivision. For a polynomial of degree $d$, the triangular de Casteljau recursion takes $d(d+1)/2$ coefficient updates per subdivision (appendix~\ref{app:bernstein}), while the number of subdivisions $S$ depends on the locations of the roots and the requested accuracy. Since a degree-$d$ polynomial has at most $d$ sign changes in its Bernstein coefficients (whose sum across subintervals cannot increase under subdivision), at most $O(d)$ intervals split at each level of the recursion tree. Given an interval-length threshold $\epsilon_\text{roots}$ (see equation~\eqref{eq:epsroots}), the tree depth is $O(1 + \log_2(1/\epsilon_\text{roots}))$, which yields the upper bound
\begin{equation}
    S = O\!\left(d\,[1+\log(1/\epsilon_\text{roots})]\right).
\end{equation}
In practice $\epsilon_\text{roots}$ is larger than $10^{-10}$ in most steps, so treating $\log(1/\epsilon_\text{roots})$ as a constant gives $S = O(d)$. The cost of Bernstein subdivision for each polynomial family is therefore bounded by $O(d^3)$, which is of the same order as the block-level Cholesky decompositions in \texttt{SDPB}. On the other hand, the Newton step costs $O(N^3)$ operations to form $P^{-1}P'$ and solve the dense Hessian system, once per outer iteration.

At large $N$ we found that most of the time was spent on the pivots in the simplex algorithm. The number of pivots this takes depends in part on how many candidates we give it. For the local maxima, figure~\ref{fig:pairs} suggests a simple estimate. As two basis points approach the same double zero of $\sigma^J$, a positive local maximum typically lies between them. Counting one maximum per pair gives about $N/2$ maxima as a rough estimate, with endpoints, other isolated extrema, and the spin range introducing modest variations around this count. In addition, the Newton step can propose one new position for each movable basis point, adding up to roughly $N$ candidates. In practice, the total number of candidates $M$ varies between roughly $3N/2$ and $3N$ (the upper end can often occur in feasibility mode), and on average $M \sim 2N$ is a good estimate.

With Devex pricing the simplex algorithm usually solves the finite LP before reaching its hard-coded limit of $2M$ pivots. In practice, about $M = O(N)$ pivots per outer iteration appears to be a good rule of thumb.\footnote{For example, in a separate stress-tensor OPE maximization with $N=171$ and $\Delta_\phi=0.505$, Devex took $13\,550$ pivots over $60$ outer iterations, or about $1.3N$ pivots per iteration.} The number $K$ of outer iterations varies relatively little in our examples. In the 3d Ising runs at \texttt{nmax}$=6,8,\ldots,22$, the number $K$ of outer iterations ranged from 27 to 58.

Most pivots are relatively cheap because they change only one column of the basis, and the eta updates then let us reuse the LU factorization. With $M=O(N)$ and a fixed LU renewal period $T$, the basis solves and reduced-cost updates take $O(N^2)$ operations per pivot, or $O(N^3)$ per outer iteration. What becomes expensive at large $N$ is rebuilding the factorization. We factor the basis at the start of each outer iteration and again every $T$ pivots ($T=20$ by default), or sooner if the updates lose accuracy. Each factorization costs $O(N^3)$, and the $O(N/T)$ scheduled renewals per outer iteration bring the total to
\begin{equation}
    t_{\rm SPLP} = O\!\left(K N^3 + \frac{K}{T} N^4\right)\,,
\end{equation}
where the $O(N^3)$ Newton step per outer iteration is already absorbed into the $K N^3$ term, while the $O(|\cJ| d^3)$ root search is subdominant at large $N$.

Asymptotically, in the large-$N$ limit, \texttt{SPLP} scales as $O(N^4)$. By contrast, the scaling of \texttt{SDPB} depends on how $d$ and $|\cJ|$ grow with \texttt{nmax}. Since \texttt{SDPB} also factors its dense $N\times N$ Gram matrix $Q$ once per interior-point iteration, its cost is at least cubic in $N$. In the 2d benchmark, both $|\cJ|$ and $d$ grow linearly with $\texttt{nmax} \sim \sqrt{N}$, so the Gram-matrix assembly $O(N^2 |\cJ| d)$ is itself $O(N^3)$, giving an estimated runtime of $O(K_{\rm IP} N^3)$ for $K_{\rm IP}$ interior-point iterations. If the iteration counts continue to vary slowly with $N$, the extra power of $N$ from LU renewals in \texttt{SPLP} helps explain why its lead narrows in figure~\ref{fig:chiraltiming}.

Although our estimates match the experimental results on a qualitative level, they should not be taken as absolute predictions for what will happen at large but finite $N$ or \texttt{nmax}. Indeed, our analysis does not take into account problem-specific prefactors, nor the solver-dependent increases of the working precision with $N$. It is therefore not guaranteed that the two timing curves will eventually cross, and it would be interesting to see what actually happens in future studies.

\section{Outlook}
\label{sec:outlook}

In this paper we have presented a primal algorithm for polynomial linear programs and demonstrated through its \texttt{Julia} implementation \texttt{SPLP} that it can outperform \texttt{SDPB} by one to two orders of magnitude on single-core conformal bootstrap benchmarks, driven by its insensitivity to polynomial degree and near-quadratic Newton convergence close to optimality. Several natural directions remain to be explored.

\subsubsection*{Parallelization}
\texttt{SDPB} is highly optimized for parallelization and can spread demanding tasks over multiple nodes almost perfectly. The parallelization of \texttt{SPLP}, on the other hand, will require some analysis. The main bottleneck here will be the simplex algorithm, which normally proceeds sequentially. Nevertheless, we see various options for parallelization, most naturally by performing the searches for candidate points in separate threads. The LU decomposition that is required frequently by the simplex algorithm can of course also be parallelized in itself, especially with arbitrary precision arithmetic, and optimizing this is also a promising future direction.

\subsubsection*{Feasibility searches}
Many conformal bootstrap studies are pure feasibility problems, where there is no physical objective and one only wishes to decide whether a primal feasible solution exists or whether a dual separating functional ($y^T q > 0$ and $y^T p^J(x) \geq 0$ for all $J, x$) rules it out. \texttt{SPLP} includes a feasibility mode of sorts: as described in subsection~\ref{subsec:furtherdetails}, in the initial stages \texttt{SPLP} already searches for a primal feasible point, and we can just terminate it as soon as one is found rather than switching to normal mode.\footnote{Alternatively, when given a zero objective \texttt{SPLP} will terminate after one step as soon as normal mode is reached, since the change in the objective \texttt{d\_obj} will also be zero.} This however leaves the problem of deciding dual feasibility, which currently can only be detected by \texttt{d\_obj} going to zero without entering normal mode (in which case \texttt{SPLP} will terminate with the message \texttt{"Converged to an infeasible point."}). This is of course highly inefficient, as the solver should not have to pass through the high-precision endgame if any separating functional suffices.

A natural way out is to push the dual functional $y$ into the \emph{interior} of the dual cone and modify feasibility mode as follows. Let us collect the basis and candidate vectors (normalized as described in subsection~\ref{subsec:simplex}) into the columns of an $N \times (N + M)$ matrix $A$. If we want to make $y^T a_i$ as large as possible for each of the columns $a_i$ of $A$ then we are naturally led to the following linear program:
\begin{equation}
    \label{dualinoutlook}
    \max_{y \in \R^N,\, t \in \R}\, t
    \qquad \text{s.t.} \qquad
    y^T q = 1\,, \quad y^T a_i \geq t \;\; \forall i\,.
\end{equation}
This is just the dual of a slightly modified version of our original linear program, obtained by introducing a new parameter $s$ and solving
\begin{equation}
    \min_{w \geq 0,\, s \in \R}\, s
    \qquad \text{s.t.} \qquad
    A w - s q = 0\,, \quad \sum_i w_i = 1\,,
\end{equation}
which can be solved directly with small modifications of the primal simplex code.\footnote{To get started, we would include $a_0 = +q$ as one extra column in $A$ to find a starting feasible point with $w_0 = s = 1$ and all other $w_i = 0$; on the dual side this merely caps $t \leq 1$. One then needs to do a sequence of degenerate pivots where one swaps out a column with zero coefficient for another column \emph{whose coefficient will remain zero}. This does not move the objectives, but changes the functional $y$. After finitely many such degenerate pivots one either terminates immediately if all $y^T a_i \geq 1$, or one starts moving on the primal side as well. In the latter case one can show that $a_0$ must get swapped out on the first step, and it will not re-enter.} If $s < 0$ is ever reached during the simplex pivots then $\lambda_i = - w_i / s$ is an exact primal feasible solution and we can stop immediately. Conversely, if there is no feasible point we will reach an optimum with $s^* > 0$, and we can read off a dual vector $y^*$ which solves equation \eqref{dualinoutlook}, so in particular $y^{*T} a_i$ is strictly positive for every basis and candidate column in $A$. We can then check whether $y^{*T} p^J(x) \geq 0$ also globally for all $J$ and $x$, for example via the Bernstein basis, to certify dual feasibility well before double zeroes or high precision are needed. Any remaining negative minima then supply a slightly different set of candidate points of type II for the next iteration.

It would be interesting to implement this algorithm for the feasibility search in a future version of \texttt{SPLP} and measure the possible speedup compared to \texttt{SDPB}.\footnote{See also \cite{Reehorst:2026xnt} for a related recent discussion of Slater margins and feasibility instabilities in \texttt{SDPB}.} In fact, it would already be interesting to see if this modification could shorten the relatively long time spent searching for a feasible point in the current version of \texttt{SPLP}. Note finally that in feasibility mode we could benefit significantly from warm-starting, as is the case for \texttt{SDPB}.

\subsubsection*{Multiple correlator programs}
Large-scale conformal bootstrap studies almost invariably involve multiple correlators and therefore lead to polynomial matrix programs (PMPs) rather than scalar PLPs. In appendix~\ref{app:mixed} we outline how our algorithm extends to PMPs by combining our pivot and Newton steps with a matrix Bernstein subdivision search for type-II candidates. Initial tests already show promising speedups over \texttt{SDPB} on the mixed-correlator 3d Ising system. We plan to further explore this direction in the near future.

\subsubsection*{Beyond polynomials}
Our algorithm uses the polynomial nature of the $p^J(x)$ and $\xi^J(x)$ only for rigorously finding the (local) maxima of $\sigma^J(x)$. Finding these maxima is essential to guarantee convergence to the global optimum: the algorithm should not terminate if there is any region where $\sigma^J(x)$ is still positive (beyond numerical errors).

For general non-polynomial but twice differentiable $p^J(x)$ and $\xi^J(x)$ there is no guaranteed algorithm that finds all the maxima. However, if the user has such an algorithm at their disposal in their specific case, or if they are willing to sacrifice some rigor and work with approximate root-finding algorithms, then \texttt{SPLP} can easily be extended to such cases. All that needs to be done is to replace the search for the candidate points of type II with any custom maximum-finding algorithm.\footnote{One method for finding the local extrema of a non-polynomial function that worked well for the numerical conformal bootstrap was already described in \cite{el-showkSolving3dIsing2014}.} Doing so would make \texttt{SPLP} useful also for the numerical searches with analytic functionals of \cite{Ghosh:2023onl}, as well as possibly for the numerical S-matrix bootstrap of \cite{Paulos:2017fhb}.

\subsubsection*{Philosophy}
The numerical conformal bootstrap has largely settled on a single algorithm, recasting polynomial (matrix) positivity as a semidefinite program solved by primal-dual interior-point methods. It has undoubtedly been a successful choice, and its implementation in the highly optimized \texttt{SDPB} in particular has led to many impressive physics results. However, it is worthwhile, interesting and fun to continue searching for alternative algorithms. We hope this work will also encourage further explorations of numerical methods for the bootstrap.

\section*{Acknowledgments}
We are grateful to Rajeev Erramilli, Yu Nakayama, Slava Rychkov and Zechuan Zheng for discussions. We wholeheartedly thank Dalimil Maz\'a\v{c} and the IHES for enabling our collaboration. This work was performed using HPC resources from GENCI--IDRIS (Grant AD010517333). BvR acknowledges funding from the European Union through the ERC project ``QFTinAdS'' (project number 101087025).

The ideas behind our algorithm, namely the two-step procedure, the inclusion of Newton candidate points, variable precision, and the subdivision procedure of appendix~\ref{app:mixed} were all human inventions. AI suggested the use of the Devex algorithm and taught us that the polynomials $x^k (1-x)^{n-k}$ form a Bernstein basis to which the de Casteljau algorithm applies. The code of \texttt{SPLP} was hand-written with minimal AI assistance. LLMs did help us with the writing and presentation of the paper.

\appendix

\section{Duality}
\label{app:duality}

In this appendix we describe the dual perspective which is more familiar in the numerical conformal bootstrap, and we explain how the algorithm used for \texttt{SPLP} constructs an extremal functional.

Consider first the continuous linear program
\begin{equation}
    \begin{aligned}
        \max_{\{\mu_J\geq 0\}}\quad
        & \sum_{J\in\mathcal{J}}\int_0^1 \xi^J(x)\,\mathrm{d}\mu_J(x),\\
        \mathrm{s.t.}\quad
        & \sum_{J\in\mathcal{J}}\int_0^1 p^J(x)\,\mathrm{d}\mu_J(x)=-q,
    \end{aligned}
\end{equation}
where $p^J(x)\in\mathbb{R}^N$ and each $\mu_J$ is a non-negative measure, with the displayed integrals assumed finite. Its dual is the semi-infinite linear program
\begin{equation}
    \label{dualprogram}
    \begin{aligned}
        \min_{y\in\mathbb{R}^N}\quad
        & -q^T y,\\
        \mathrm{s.t.}\quad
        & y^T p^J(x)-\xi^J(x)\geq 0,
        \qquad J\in\mathcal{J},\quad x\in[0,1].
    \end{aligned}
\end{equation}
This is the familiar form of the linear program solved in the numerical conformal bootstrap: the dual vector $y$ defines a linear functional on the space of constraint vectors, and needs to be chosen such that a continuous infinity of positivity constraints is obeyed.

Any feasible measure with more than $N$ support points has linearly dependent vectors $p^{J_k}(x_k)$ and is therefore not an extreme point of the feasible set. More precisely, by the conic version of Carath\'eodory's theorem (applied on the boundary of the cone generated by $\big(\xi^J(x),\, p^J(x)\big) \in \mathbb{R}^{N+1}$), any attained optimum of the linear objective is achieved on at most $N$ support points, admitting a discrete representation of the form \eqref{linearconstraint} and justifying the primal approach taken here. Note that the number of support points can be smaller than $N$: when two nearby basis points in the same family merge at convergence, their contributions combine into a single column with the sum of their weights.

Now suppose we have any primal point $(x_k, J_k)$ with $k \in \{1, \ldots, N\}$, with associated coefficient vector $\lambda = - P^{-1} q$ and objective $\xi^T \lambda$ in the notation of subsection \ref{subsec:pivot}. We then define the dual vector $y$ via
\begin{equation}
    y^T = \xi^T P^{-1}\,.
\end{equation}
With this choice the primal objective and dual objective have the same value,
\begin{equation}
    -q^T y=\xi^T P^{-1}(-q)=\xi^T\lambda.
\end{equation}
The dual constraints in \eqref{dualprogram} are however only obeyed if
\begin{equation}
    y^T p^J(x) - \xi^J(x) = - \sigma^J(x) \geq 0\,,
\end{equation}
for all $x$ and $J$. This, of course, is just the condition of primal optimality discussed in subsection \ref{subsec:optimal}.

This highlights the essence of the primal approach: we reach optimality from the primal side by reducing the violations of feasibility on the dual side. In the numerical conformal bootstrap the resulting $y$ is the coefficient vector of the extremal functional. Its zeroes correspond to the $(x_k, J_k)$ of the extremal spectrum, which on the primal side can be directly read from the basis.

\section{Bernstein basis root-finding}
\label{app:bernstein}
As discussed in section~\ref{subsec:setup}, compactification maps the original semi-infinite domain to $[0,1]$, with the lower endpoint mapped to $x=0$ and infinity to $x=1$. A convenient set of polynomials on this interval are the Bernstein basis polynomials,
\begin{equation}
    b_k(x)=\binom{n}{k}x^k(1-x)^{n-k},
    \qquad k=0,\ldots,n.
\end{equation}
Any polynomial of degree at most $n$ can be written as
\begin{equation}
    p(x)=\sum_{k=0}^{n}B_k b_k(x),
\end{equation}
where the $B_k$ are its Bernstein coefficients.
The signs of the coefficients constrain the number of roots. To see this, consider the transformation
\begin{equation}
    (1+t)^n p\left(\frac{t}{1+t}\right)
    =\sum_{k=0}^{n}\binom{n}{k}B_k t^k.
\end{equation}
The map $x=t/(1+t)$ takes $(0,\infty)$ to $(0,1)$ and preserves roots and their multiplicities. Descartes' rule of signs therefore implies that the number of roots of $p$ in $(0,1)$, counted with multiplicity, is at most the number of sign changes in $(B_0,\ldots,B_n)$, with zero coefficients omitted, and differs from it by an even integer. In particular, zero sign changes exclude roots, while one sign change guarantees exactly one simple root.

The same sign-variation test applies to any subinterval $[a,b]$ by expressing $p(a+(b-a)s)$ in the Bernstein basis for $s \in [0,1]$. This suggests isolating the roots by repeatedly subdividing the interval and applying the test on each subinterval. For simple roots, subdivision can continue until the test excludes the presence of roots or isolates a single root in each open subinterval, with roots at the endpoints treated separately. The Bernstein basis admits an inexpensive and numerically stable subdivision method, the de Casteljau algorithm, which we sketch below.

Suppose we wish to split the current interval $x \in [0,1]$ at a point $u \in (0,1)$; typically $u$ is the midpoint $1/2$. We then use the substitution
\begin{equation}
    x = u s, \qquad x = u + (1-u)s
\end{equation}
respectively for the left and right subinterval, with in both cases $s \in [0,1]$. We then wish to compute the coefficients of the two polynomials in $s$ given by
\begin{equation}
    s \mapsto p(us), \qquad s \mapsto p(u + (1-u)s)\,.
\end{equation}
Let $B_k^{\mathrm{L}}$ and $B_k^{\mathrm{R}}$ be the Bernstein coefficients of $p(us)$ and $p(u+(1-u)s)$. Then we claim that these can be computed by the recurrence
\begin{equation}
    \begin{aligned}
    &B_i^{(0)}=B_i,
    \qquad
    B_i^{(r)}
    =(1-u)B_i^{(r-1)}+uB_{i+1}^{(r-1)},
    \qquad
    \begin{aligned}
        r&=1,\ldots,n,\\
        i&=0,\ldots,n-r.
    \end{aligned}\\
    &B_k^{\mathrm{L}}=B_0^{(k)},
    \qquad
    B_k^{\mathrm{R}}=B_k^{(n-k)},
    \qquad k=0,\ldots,n.
    \end{aligned}
\end{equation}
We leave the verification of this algorithm to the reader. Note that the computation consists almost entirely of additions, which are relatively cheap. The only exceptions are the multiplications with $u$ and $1-u$, but for $u = 1/2$ this is just a bit shift operation and therefore carries almost no computational cost.

\subsubsection*{Implementation}
In practice we split each interval at its midpoint, \emph{i.e.} we always picked $u = 1/2$. On each subinterval $[a,b]$ we first check for exact roots at the endpoints by testing whether $B_0 = 0$ or $B_n = 0$ (which correspond to $p(a) = 0$ and $p(b) = 0$, respectively); whenever this occurs, we record the corresponding endpoint $a$ or $b$ directly in the list of candidate roots. For the remaining subinterval we check if there are any sign changes in the Bernstein coefficients, and we discard the interval if this is not the case. If there are sign changes we subdivide further, until the interval size falls below a threshold $\epsilon_\text{roots}$, at which point we return the midpoint $(a+b)/2$ of the interval as an approximate root.

After some experimentation we decided to specify $\epsilon_\text{roots}$ as follows. As we explained in the main text, it is natural for at least some of the basis points to approach each other in pairs as we approach optimality. We can thus think of the \emph{minimal} distance $d_\text{min}$ between any two basis points (of the same $J$) as a proxy for the resolution of the current iteration. When the basis points are far apart it presumably makes no sense to determine the roots very precisely, since the local extrema of the $\sigma^J(x)$ polynomials are in any case just proxies for the most promising candidate points. We therefore decided to set
\begin{equation}
    \label{eq:epsroots}
    \epsilon_\text{roots} = \min(d_\text{min} / 2,\, 10^{-5})\,.
\end{equation}
Here the upper cap of $10^{-5}$ keeps the search reasonably accurate early in a run when the basis points are still far apart (or when no family contains more than one basis point), while $d_\text{min}/2$ ensures that as the basis points (which we recall are also zeroes of the $\sigma^J(x)$ polynomials) approach each other we determine the roots increasingly precisely.

Two additional filtering steps are then applied before passing the roots to the simplex solver, in order to avoid duplicate or near-duplicate candidate columns. First, adjacent subintervals may both report the same shared endpoint (when $B_0 = 0$ or $B_n = 0$) or two midpoints bracketing the same root. To remove such duplicates, we sort all collected roots for a given family $J$ in ascending order and scan through them, retaining a root only if its distance from the previously retained root is strictly greater than $\epsilon_\text{roots}$. Second, we handle the global endpoints $x = 0$ and $x = 1$ explicitly: we discard any root lying within $\epsilon_\text{roots}$ of either endpoint (keeping only roots in $(\epsilon_\text{roots}, 1 - \epsilon_\text{roots})$), and then append $x = 0$ to the candidate list only if $x = 0$ is not already present in the current basis for family $J$ (and similarly for $x = 1$). Finally, among the surviving interior roots and endpoints we keep only those with $\sigma^J(x) > 0$.

Of course, as discussed above, the final stage of convergence is dominated by Newton candidate points, so at the highest resolutions the local maxima actually play only a very small role. It is nevertheless important to include them at every step since they prevent convergence to a local optimum. One can for example imagine that $\sigma^J(x)$ suddenly turns positive at some small interval far away from the basis points; the Newton candidate points may never detect this region but the local maxima candidate points will.

\section{New Bernstein-type method and polynomial matrix programs}
\sectionmark{Polynomial matrix programs}
\label{app:mixed}

Multi-correlator problems in the numerical conformal bootstrap lead to polynomial matrix programs. In this appendix we explain how \texttt{SPLP} extends to them. The pivot operation and the simplex step are unchanged. The new ingredient is the search for local maxima, for which we first introduce the following modified Bernstein subdivision method.

\subsection{Another Bernstein subdivision method}
Note that the Bernstein basis polynomials
\begin{equation}
    b_k(x)=\binom{n}{k}x^k(1-x)^{n-k},
\end{equation}
are non-negative for $x \in [0,1]$ and sum to 1. The polynomial $p(x) = \sum_k B_k b_k(x)$ is therefore a \emph{convex} combination of the Bernstein coefficients $B_k$ and must obey the bounds
\begin{equation}
    \min_k B_k \leq p(x) \leq \max_k B_k\,.
\end{equation}
This leads us to propose the following routine for selecting candidate points of type II inside an interval $x \in [0,1]$:
\begin{enumerate}
    \item If $\max_k B_k < 0$ then $p(x)$ is uniformly negative, so we discard the interval.
    \item Decide if $p(x)$ attains a maximum at an endpoint, i.e., check whether $\max_k B_k$ equals either $p(0) = B_0$ or $p(1) = B_n$. If so, discard the interval. If there is no adjacent subinterval to the left or to the right, respectively, return the corresponding endpoint as a candidate point.\footnote{\label{footnote:careful}A careful programmer would also consider the case where an endpoint is exactly a local maximum, \emph{i.e.} it is the maximum both of the subinterval to the left and to the right of it. In this highly unlikely case the endpoint should also be returned as a candidate point.}
    \item If neither of the above conditions are met then subdivide the interval at the midpoint, find the Bernstein basis for the left and right subinterval, and repeat the above two steps for each subinterval.
\end{enumerate}
We then terminate the above computation whenever an interval length is smaller than $\epsilon_\text{roots}$, when we return the midpoint of the interval as another candidate point.

The candidate points so obtained are guaranteed to contain any \emph{global} positive maximum of $p(x)$ inside $[0,1]$, up to an error $\epsilon_\text{roots}$.
This suffices to prevent the algorithm from taking the Newton step towards a local optimum, so we do not expect this modified routine to affect the global convergence of our algorithm.

Unlike our current approach, with this method we may not get all of the \emph{local} maxima in the process, which may affect the speed at which our algorithm converges. This needs to be investigated. Note, however, that small variations of this algorithm are easily possible and we can pick the one giving the best convergence rate. For example we can start with an initial division of the full interval into a handful of subintervals, and then apply the above routine to find the global positive maximum inside each of them. (For polynomial linear programming one would naturally split the original interval at the basis points where we know $p(x)$ vanishes.)

We claim that this algorithm will generally terminate well before every interval has size $\epsilon_\text{roots}$. This is because of the following limiting behavior of the Bernstein polynomials upon repeated subdivisions. Consider a very small interval $I = [a,b]$ of width $h \colonequals b - a$. Let $p(x)$ be the polynomial in Bernstein form for the variable $s \in [0,1]$, defined through $x = a + h s$, so:
\begin{equation}
    p(a + h s) = \sum_{k = 0}^n B_k b_k(s)\,.
\end{equation}
To see what happens as $h \to 0$, we can express the Bernstein coefficients in terms of the derivatives at (say) the left endpoint, $p^{(j)}(a)$, as follows:
\begin{equation}
    \label{coeff}
    B_k = \sum_{j=0}^{k} \frac{\binom{k}{j}}{\binom{n}{j}}\, \frac{h^j}{j!}\, p^{(j)}(a)
    = p(a) + \frac{k}{n}\, h\, p'(a) + O(h^2)
    = p(x_k) + O(h^2)\,,
    \qquad x_k = a + \frac{k}{n}\, h\,.
\end{equation}
Each $B_k$ thus approximates the value of $p$ at a point $x_k$ of the interval. But as we send $h \to 0$ every smooth function $p(x)$ looks approximately linear, and therefore the $B_k$ should increase or decrease monotonically. Condition 2 thus triggers as soon as this linear approximation is reasonable, independently of $\epsilon_\text{roots}$.

\subsection{Polynomial matrix programs}
Recall that in the numerical conformal bootstrap an operator $\cO$ that appears in several OPEs contributes to the crossing equations via a quadratic form in its OPE coefficients $\vec\lambda_{\cO} \in \R^{m_J}$,
\begin{equation}
    \vec\lambda_{\cO}^T\, V^J(x)\, \vec\lambda_{\cO}\,,
    \qquad
    V^J(x) = \big(V^J_1(x), \ldots, V^J_N(x)\big)\,.
\end{equation}
Here $V^J(x)$ takes the place of $p^J(x)$: it is an $N$-dimensional vector whose entries $V^J_A(x)$ are real symmetric $m_J \times m_J$ matrices of polynomials, and the quadratic form is taken in each entry. The objective is likewise a quadratic form with a single symmetric matrix of polynomials $\Xi^J(x)$. The OPE coefficients cannot be used directly as variables of a linear program, since they enter quadratically and have no definite sign. Instead we write
\begin{equation}
    \vec\lambda_{\cO} = \sqrt{\lambda}\, \vec u\,,
    \qquad \lambda = \lVert\vec\lambda_{\cO}\rVert^2 \geq 0\,,
    \qquad \lVert\vec u\rVert = 1\,,
\end{equation}
so that the contribution $\lambda\, \vec u^{\,T} V^J(x)\, \vec u$ is linear in the non-negative weight $\lambda$. A point is now a triplet $(J, x, \vec u)$, where $\vec u \in \R P^{m_J-1}$ since $\vec u$ and $-\vec u$ give the same column. The coefficients $\lambda$ are then determined by solving the usual linear equation, and when they are all positive the problem is feasible. To lighten the notation we drop the arrow on $u$ from now on.

In the matrix program setup it is clear that we can introduce candidate points of type I (constant vectors) and of type III (Newton points), where for the latter we have to take derivatives both with respect to $x$ and with respect to $u$. The harder part is to find the points of type II, which we recall are essential for global convergence. Fortunately, our algorithm of the previous subsection offers a solution.

\subsection{Search for local maxima}
To find candidate points in the polynomial matrix program, we first repeat the pivot analysis of subsection~\ref{subsec:pivot}. Given a basis of $N$ triplets $(J_k, x_k, u_k)$ with $k = 1, \ldots, N$, each basis point yields an $N$-dimensional column vector $u_k^T V^{J_k}(x_k)\, u_k$ (whose $A$-th component is $u_k^T V^{J_k}_A(x_k)\, u_k$) and a scalar objective coefficient $u_k^T \Xi^{J_k}(x_k)\, u_k$. Collecting the $N$ columns into the $N \times N$ basis matrix $P$,
\begin{equation}
    P = \begin{pmatrix} u_1^T V^{J_1}(x_1)\, u_1 & \ldots & u_N^T V^{J_N}(x_N)\, u_N \end{pmatrix}\,,
\end{equation}
and the $N$ objective coefficients into the vector $\xi \in \R^N$ with components $\xi_k \colonequals u_k^T \Xi^{J_k}(x_k)\, u_k$, the linear constraint is again $\lambda = - P^{-1} q$ and the objective is $\xi^T \lambda$.

Adding now a candidate point $(\hat J, \hat x, \hat u)$ with weight $\hat \lambda > 0$ shifts the basis weights by $\delta \lambda = - P^{-1} \big(\hat u^T V^{\hat J}(\hat x)\, \hat u\big)\, \hat \lambda$, and the resulting net change in the objective is $\hat \lambda\, \sigma^{\hat J}(\hat x, \hat u)$, where the reduced cost is
\begin{equation}
    \sigma^J(x, u) \colonequals - \xi^T P^{-1} \big(u^T V^J(x)\, u\big) + u^T \Xi^J(x)\, u = u^T S^J(x)\, u\,.
\end{equation}
Here we factored out the quadratic form in $u$ to define the real symmetric $m_J \times m_J$ matrix of polynomials
\begin{equation}
    S^J(x) \colonequals \Xi^J(x) - \sum_{A=1}^{N} \big(\xi^T P^{-1}\big)_A\, V^J_A(x)\,.
\end{equation}
(In the dual language of appendix~\ref{app:duality}, the vector $P^{-T}\xi$ is again the dual vector $y$.) Just as in equation \eqref{xhatcondition}, a candidate point $(J, x, u)$ improves the objective if and only if $\sigma^J(x, u) > 0$. At fixed $x$ the best unit vector $u$ is the top eigenvector of $S^J(x)$, with reduced cost
\begin{equation}
    f^J(x) \colonequals \max_{\lVert u\rVert=1} \sigma^J(x, u) = \lambda_{\max}\big(S^J(x)\big)\,.
\end{equation}
The optimality condition \eqref{optimalitycondn} then becomes $\sigma^J(x, u) \leq 0$ for all unit vectors $u$ and $x \in [0,1]$, or equivalently $- S^J(x) \succeq 0$ on $[0,1]$, which is the positivity constraint of the polynomial matrix programs of \cite{Simmons-Duffin:2015qma}.

Unlike in the scalar case, $f^J(x)$ is not a polynomial: it is the largest root of the characteristic polynomial $f \mapsto \det\big(S^J(x) - f \, I\big)$, which is typically of high degree and is not differentiable at eigenvalue crossings. Finding the roots of its derivative is therefore impractical. Fortunately, the modified Bernstein subdivision method of the first subsection does not require derivatives and carries over directly to polynomial matrices.

Dropping the label $J$, consider an interval $I = [a, b]$ of width $h = b - a$ and expand $S$ entry by entry in the Bernstein basis on $s \in [0, 1]$,
\begin{equation}
    S(a + hs) = \sum_{k=0}^{n} B_k\, b_k(s)\,,
    \qquad s \in [0,1]\,,
\end{equation}
where the $B_k$ are real symmetric $m \times m$ matrices, and we have the exact endpoint values $B_0 = S(a)$ and $B_n = S(b)$. Because the $b_k(s)$ are non-negative and sum to $1$, every $S(x)$ on $I$ is a convex combination of the $B_k$. Moreover, $\lambda_{\max}$ is a convex function on symmetric matrices (being the maximum over $\lVert u\rVert = 1$ of the linear functions $u^T M u$). It follows immediately that
\begin{equation}
    \label{matrixbound}
    f(a + hs) \leq \sum_{k=0}^{n} b_k(s)\, \lambda_{\max}(B_k) \leq \max_k\, \lambda_{\max}(B_k)\,.
\end{equation}
We also have the same convergence argument as before: applying \eqref{coeff} entry by entry shows that $B_k = S(x_k) + O(h^2)$ with $x_k = a + \frac{k}{n} h$, which implies $\lambda_{\max}(B_k) = f(x_k) + O(h^2)$. Just as in the scalar case, on any sufficiently narrow interval that does not contain an interior local maximum of $f(x)$, the largest of the $\lambda_{\max}(B_k)$ sits at one of the endpoints $k = 0$ or $k = n$.

We can therefore run essentially the same subdivision routine as in the scalar case. On an interval parametrized by $x \in [0,1]$ we perform the following steps:
\begin{enumerate}
    \item If $\lambda_{\max}(B_k) < 0$ for all $k$ then $f(x) < 0$ everywhere, so we throw away the interval.
    \item Check whether $f(x)$ attains its maximum at an endpoint, i.e., whether $\max_k \lambda_{\max}(B_k)$ equals either $f(0) = \lambda_{\max}(B_0)$ or $f(1) = \lambda_{\max}(B_n)$. If so, we throw away the interval. We again return the corresponding endpoint as a candidate point whenever there is no adjacent interval.\footnote{Footnote \ref{footnote:careful} also applies here.}
    \item If neither of the above conditions is met, subdivide the interval at its midpoint using the de Casteljau algorithm entry by entry, and repeat the above two steps on each subinterval.
\end{enumerate}
As before, we terminate the subdivision once an interval has width smaller than $\epsilon_\text{roots}$ of equation~\eqref{eq:epsroots}, returning its midpoint as a candidate point. For every candidate position $x$ we take $u$ to be the top eigenvector of $S(x)$ and add $(J, x, u)$ to the candidate points.

In practice, we only need to compute eigenvalues at the endpoints $B_0 = S(0)$ and $B_n = S(1)$ to obtain $f(0)$ and $f(1)$. For all interior matrices $B_k$ ($1 \leq k \leq n - 1$), steps 1 and 2 only ask whether $\lambda_{\max}(B_k) \leq t$ for a known threshold $t \in \{0, f(0), f(1)\}$, which is equivalent to $t I - B_k \succeq 0$ and can be certified cheaply and rigorously using a Cholesky factorization.

An implementation of this extension, including the Newton step, can be found on the \texttt{mixedcorr} branch of the \texttt{SPLP} repository. It has not yet been benchmarked systematically, but in preliminary single-core tests on the mixed $\sigma$, $\epsilon$ system of the three-dimensional Ising model at low \texttt{nmax} it already converges faster than \texttt{SDPB}.

\section{Devex pricing}
\label{app:devex}
At each outer iteration, the simplex algorithm selects an improved basis from the $N$ current basis points and the $M$ newly generated candidates. We now explain how it chooses the entering column at each pivot. The motivation for steepest-edge pricing, and its inexpensive Devex approximation~\cite{harrisPivotSelection1973}, is to balance rapid objective improvement against large changes in the basic coefficients that can cut the feasible step short.

Order the $N+M$ points so that the first $N$ form the current basis, with columns collected in the basis matrix $P$, and the remaining $M$ are nonbasic candidates with columns $p_j = p^{J_j}(x_j)$ ($j = N+1,\ldots,N+M$). Let $\lambda \in \mathbb{R}^{N+M}$ denote the full vector of coefficients (whose nonbasic entries vanish), and write $\lambda_B \in \mathbb{R}^N$ for its basic components $1,\ldots,N$. Increasing a single nonbasic coefficient $\lambda_j$ from zero to $t$, while keeping the other nonbasic coefficients zero, preserves the linear constraint \eqref{linearconstraint} if
\begin{equation}
    \lambda_j(t)=t,\qquad
    \lambda_B(t)=\lambda_B-tP^{-1}p_j.
\end{equation}
In the full coefficient space this moves along the edge direction $d_j \in \mathbb{R}^{N+M}$,
\begin{equation}
    \lambda(t)=\lambda+td_j,\qquad
    (d_j)_j=1,\qquad (d_j)_B=-P^{-1}p_j,
\end{equation}
with all other components zero. By \eqref{sigmadefinition}, the reduced cost $\sigma_j=\sigma^{J_j}(x_j)$ gives the objective improvement per unit $t$:
\begin{equation}
    c(\lambda+td_j)-c(\lambda)=t\sigma_j.
\end{equation}

For an improving candidate ($\sigma_j>0$), we increase $t$ until the first decreasing basic coefficient hits zero, which determines the leaving variable via the ratio test:
\begin{equation}
    t_j^{\max}=\min_{1\leq i\leq N:\,(d_j)_i<0}
    \frac{\lambda_i}{-(d_j)_i},
    \qquad \Delta c_j=t_j^{\max}\sigma_j.
\end{equation}
(If no basic coefficient decreases, the problem is unbounded along $d_j$; if $t_j^{\max}=0$, the pivot is degenerate.) Dantzig's rule simply picks the candidate with the largest $\sigma_j$, ignoring how rapidly the basic coefficients drop and thus risking a short feasible step $t_j^{\max}$. Steepest-edge pricing~\cite{goldfarbSteepestEdge1977} accounts for the overall rate of change of the coefficient vector by normalizing $\sigma_j$ with the Euclidean length of the edge direction,
\begin{equation}
    \lVert d_j\rVert=\sqrt{1+\lVert P^{-1}p_j\rVert^2}\,,
\end{equation}
and choosing the nonbasic candidate with $\sigma_j>0$ that maximizes the slope
\begin{equation}
    \frac{\sigma_j}{\lVert d_j\rVert}\,,
\end{equation}
\emph{i.e.}\ the objective gain per unit distance $t\lVert d_j\rVert$ moved in coefficient space. Note that the direction norm does not determine the feasible step $t_j^{\max}$, which also depends on which basic coefficients decrease and how close they are to zero. Steepest edge therefore remains a heuristic comparing slopes rather than full-step gains $t_j^{\max}\sigma_j$, and its geometry depends on the relative scaling of the columns (which is why \texttt{SPLP} rescales each column by its largest entry before launching the simplex solver, as noted in section~\ref{subsec:simplex}).

Maintaining the exact norms $\lVert d_j\rVert$ across pivots requires additional linear solves. A Devex-style rule replaces each squared norm $\lVert d_j\rVert^2$ with an inexpensive positive weight $w_j$ and maximizes the approximate score
\begin{equation}
    \frac{\sigma_j}{\sqrt{w_j}}\,.
\end{equation}
To obtain a cheap update rule for the weights, we use the fact that after a pivot the new edge directions $d'_j$ can be updated directly from the old ones rather than recomputed from scratch. Suppose candidate $\mathrm{in}$ enters the basis and basic variable $k \in \{1,\ldots,N\}$ leaves. Using the basis before the pivot, define the $k$-th row of the transformed nonbasic columns,
\begin{equation}
    \alpha_j \colonequals (P^{-1}p_j)_k = e_k^T P^{-1}p_j = -(d_j)_k\,.
\end{equation}
Because $k$ was chosen by the ratio test, $(d_{\mathrm{in}})_k < 0$ and hence $\alpha_{\mathrm{in}} > 0$. Now consider any other nonbasic candidate $j \neq \mathrm{in}$. Since variable $k$ has just left the basis, it must remain zero when $j$ is increased after the pivot, so the new edge direction $d'_j$ must satisfy $(d'_j)_k = 0$. Subtracting a multiple of $d_{\mathrm{in}}$ from $d_j$ to cancel the $k$-th component gives
\begin{equation}
    d'_j = d_j - \frac{\alpha_j}{\alpha_{\mathrm{in}}}\,d_{\mathrm{in}}\,.
\end{equation}
Both $d_j$ and $d_{\mathrm{in}}$ preserve the linear constraint, so this linear combination does as well; it also preserves $(d'_j)_j = 1$ and keeps all other new nonbasic entries zero, which uniquely determines $d'_j$. Its exact squared length is therefore
\begin{equation}
    \lVert d'_j\rVert^2
    = \lVert d_j\rVert^2
    - 2\frac{\alpha_j}{\alpha_{\mathrm{in}}}\,d_j^T d_{\mathrm{in}}
    + \left(\frac{\alpha_j}{\alpha_{\mathrm{in}}}\right)^2 \lVert d_{\mathrm{in}}\rVert^2\,.
\end{equation}
The cross term depends on the angle between $d_j$ and $d_{\mathrm{in}}$, which cannot be recovered from scalar weights alone. Instead of simply omitting it (which would add a positive contribution at every pivot even when the cross term partially cancels), the Devex-style update approximates the squared length of $d_j - (\alpha_j/\alpha_{\mathrm{in}})\,d_{\mathrm{in}}$ by the larger of the two squared terms. This is accurate when one term is much smaller than the other, and only a rough estimate when their lengths are comparable. Since $(d'_j)_j = 1$ guarantees $\lVert d'_j\rVert^2 \geq 1$, we also enforce a lower bound of $1$, giving
\begin{equation}
    w'_j = \max\!\left\{1,\; w_j,\; \left(\frac{\alpha_j}{\alpha_{\mathrm{in}}}\right)^2 w_{\mathrm{in}}\right\},
    \qquad j\text{ nonbasic},\quad j\neq\mathrm{in}\,.
\end{equation}
For the leaving variable $k$ (now nonbasic), scaling $d_{\mathrm{in}}$ by $-1/\alpha_{\mathrm{in}}$ preserves the linear constraint, sets its $k$-th component to $1$, and leaves all other new nonbasic components zero, so $d'_k = -d_{\mathrm{in}}/\alpha_{\mathrm{in}}$. Applying the same approximation and lower bound yields
\begin{equation}
    w'_k = \max\!\left\{1,\; \frac{w_{\mathrm{in}}}{\alpha_{\mathrm{in}}^2}\right\}\,.
\end{equation}

All quantities on the right-hand side refer to their values before the pivot. At the start of each simplex sweep we initialize all weights to $w_j = 1$. Notice that the pivot row $e_k^T P^{-1}$, from which the $\alpha_j$ are obtained, is already computed during the pivot for the eta and reduced-cost updates (section~\ref{subsec:simplex}), so updating the Devex weights adds negligible cost.
\bibliography{report}

\end{document}